\documentclass[11pt]{article} 
\usepackage{longtable}
\usepackage[utf8]{inputenc} 

\usepackage{todonotes}
\usepackage{amsmath}
\usepackage{xr-hyper} 
\usepackage{hyperref} 
\usepackage[utf8]{inputenc}
\usepackage{hyperref}
\usepackage{amssymb}
\usepackage{natbib}
\usepackage{float}
\usepackage{booktabs}
\usepackage{multirow}
\usepackage{url}
\usepackage{xurl}
\usepackage{booktabs}
\usepackage{amsmath}
\usepackage{xcolor}
\usepackage[normalem]{ulem}

\usepackage{geometry} 
\usepackage{xcolor}
\usepackage{soul}
\sethlcolor{yellow}

\usepackage{graphicx} 

\usepackage[parfill]{parskip} 

\usepackage{booktabs} 
\usepackage{array} 
\usepackage{paralist} 
\usepackage{verbatim} 
\usepackage{subcaption}

\usepackage{fancyhdr} 
\usepackage{sectsty}
\allsectionsfont{\sffamily\mdseries\upshape} 

\usepackage[nottoc,notlof,notlot]{tocbibind}
\usepackage[titles,subfigure]{tocloft}

\usepackage{authblk}
\title{European shortage risks in critical medicine supply chains
}

\author[1,2,3$\S$]{Elma Dervic}
\author[1,2,3$\S$]{Alessandro Pesce}
\author[4]{Liubov Melnikova}
\author[5]{Andy Haines}
\author[3,2,1]{Peter Klimek}

\affil[1]{Supply Chain Intelligence Institute Austria (ASCII), Vienna, Austria}
\affil[2]{Complexity Science Hub Vienna, Vienna, Austria}
\affil[3]{Medical University of Vienna, Center for Medical Data Science, Institute of the Science of Complex Systems, Vienna, Austria}
\affil[4]{Technical University Vienna, Austria}
\affil[5]{Centre on Climate Change and Planetary Health, London School of Hygiene and Tropical Medicine, London, United Kingdom}

\date{}

\begin{document}
\maketitle
$\S$ These authors contributed equally to this work.

\begin{abstract}

Shortages of critical medicines in the European Union are often attributed to geographically concentrated production of active pharmaceutical ingredients (APIs). 
From four European regulatory databases, we built an open dataset of EU critical and WHO essential medicine manufacturers. We identify 34 critical and 59 essential medicines with only one European-registered API manufacturer and find US-registered alternatives for about half.
Using Germany's shortage register, we find shortages associated with manufacturers' location rather than number. Including API-level sources, a 10-percentage-point higher share in China was associated with twofold higher odds of shortage among critical medicines (odds ratio 2.10, 95\% CI 1.35--3.27); associations among essential medicines and with India were weaker. For antibiotics, the only category with customs data, a trade network model traces member states' direct and indirect exposure to China, offering a mechanism for this association.
Supply-risk assessments should be validated against shortages and account for dependence on specific countries, including through intermediaries.

\end{abstract}


 Medication shortages have become a persistent and, by several accounts, worsening problem worldwide~\cite{eca_2025_shortages,shukar2021drug,acosta2019medicine}. Even in high-income OECD countries, shortages have increasingly constrained access to medicines, a trend that predates the COVID-19 pandemic but was markedly exacerbated by it~\cite{chapman2022shortages}. Persistent gaps in the availability of antibiotics, cancer treatments, and other essential medicines point to structural vulnerabilities in pharmaceutical supply chains, rather than isolated one-off disruptions~\cite{casiraghi2025supply}. Shortages arise from a range of interacting causes, including manufacturing quality failures and economic disincentives for diversified production~\cite{cornelissen2025causes,zhao2023pharmaceutical}.
 This structural vulnerability also reflects how medicines are produced. Key starting materials, active pharmaceutical ingredients (APIs) and finished products are manufactured at different sites distributed across global value chains. Supply of a medicine therefore depends on a network of producers and trade flows, meaning that a disruption at one producer propagates along supply and trade links, and countries are exposed not only to their direct suppliers but also, through intermediaries, to the suppliers of those suppliers~\cite{carvalho2021supply,laber2023shock,baldwin2023hidden}. Consequently, comprehensive supply risk assessments need to look beyond single manufacturers and take these network dependencies into account.

The concentration of API production in a few countries, a recurrent explanation for shortages, compounds these mechanisms. About a third of the generic APIs supplied to the US market come from a single facility, and 62\% from at least one facility in India~\cite{socal2023competition}. For antibiotics, concentrated production in China and India, together with a post-pandemic demand rebound that industry was slow to anticipate, has been identified as a key driver of recent EU shortages~\cite{klimek2023anatomy}. Dependence often runs deeper than the finished product suggests, as nearly half of the medicines on the US Pharmacopeia's list of vulnerable medicines rely on a key starting material made in a single country. More than a quarter have several finished-product manufacturers that all depend on a single upstream source of a key starting material, so their supply only appears secure at the first tier of their supply chain~\cite{usp2025vml}. For the EU, estimates of this dependence diverge with the data: trade statistics attribute about a tenth of API imports by value, but a quarter by volume, to China and India~\cite{guinea2021eu27}, whereas for some substances, such as dicyandiamide, the key precursor of the antidiabetic metformin, most of the largest producers are in China~\cite{kirchhoff2025abhaengigkeiten}. Such asymmetries create systemic risks that trade frictions such as tariffs can amplify~\cite{casiraghi2025supply}. Concentration at a few sites also exposes supply to geopolitical conflict and climate-related disasters~\cite{nea2025radioisotopes}, as in 2024, when Hurricane Helene shut down a major US intravenous-fluid plant~\cite{lipori2025sterile}, a threat expected to grow as further temperature increases make many weather extremes more frequent and intense~\cite{ipcc2021spm}. Assessing these risks requires visibility into largely opaque supply chains~\cite{pichler2023alliance}.

EU policy has responded to these concerns. The Union list of critical medicines, first published in 2023 by the European Commission, the Heads of Medicines Agencies and the European Medicines Agency (EMA), combines clinical and supply criteria~\cite{ema_critical_2023,ema_union_methodology_2023}. This list complements the WHO Model List of Essential Medicines, which selects medicines on public-health criteria alone~\cite{who_eml}, as a register of the minimum necessary medicines for each healthcare system \cite{purgato2012essential}. The EMA's 2025 methodology to identify supply chain vulnerabilities screens medicines on the Union list with fixed-weight indicators of site diversity, the share of sites outside the EU/EEA and the concentration and diversity of marketing authorisation holders; these indicators treat all non-EU sites alike and, to our knowledge, have not been validated against observed shortages~\cite{ema_vulnerability_2025}. The Critical Medicines Act, provisionally agreed in May 2026, would make resilience criteria mandatory in public procurement and support supplier diversification and manufacturing within the EU~\cite{ec_cma_2025,council_cma_2026,brooks2026invoking}. Whether such measures should aim at reshoring production, at sourcing from politically aligned countries (friend-shoring), or at diversification more broadly remains contested, since relocation is costly and geography is only one of several causes of shortages~\cite{attinasi2023friendshoring,oecd2024securing,mitchell2024geography}. Targeting these measures requires knowing which features of a medicine's supply base are associated with shortages, that is, what makes a medicine critical from a supply rather than a clinical perspective.

Three gaps stand in the way. First, information on manufacturers and API production is dispersed across regulatory databases that differ in scope, detail and how they link sites to medicines, and regulators lack the upstream supply chain information needed to assess vulnerability~\cite{oecd2024securing}. It is therefore hard to distinguish a genuinely limited supplier base from apparent single sourcing caused by incomplete or inconsistent disclosure. Second, the dimensions of supply chain vulnerability need not coincide: a medicine may have many manufacturers yet depend on a single region, potentially inducing geopolitical risks. Evidence on which dimensions relate to shortages is scarce and comes mostly from the United States, where low prices, but not market competition, predicted generic-drug shortages~\cite{dave2018predictors}; whether dependence on particular producer countries carries risk beyond supplier counts and concentration has, to our knowledge, not been tested for the EU. Third, medicine-level records do not show how these dependencies propagate through trade, where member states with diversified direct suppliers may still depend, through intermediaries, on the same few producers. Such network exposure has been quantified for goods such as food~\cite{distefano2018shock,laber2023shock}, critical raw materials~\cite{kowalski2023raw} and semiconductors~\cite{beaumier2024cross} but, to our knowledge, not for the active substances of critical or essential medicines in the EU.

Here, we address these gaps as follows.
First, we combine four European regulatory databases (the EMA's European Public Assessment Reports (EPAR), the national registers of Germany (BfArM), the Certificates of Suitability to the European Pharmacopoeia (CEP) and the EudraGMDP database of good manufacturing practice certificates~\cite{ema_epar_data,bfarm_register,edqm_cep_data,eudragmdp2026}) into an open dataset. We compare their coverage of API manufacturers and the concentration of the supply base they show, identify medicines with a single disclosed API manufacturer and check US Food and Drug Administration (FDA) records for alternative manufacturers. Second, we link these data to Germany's national shortage register~\cite{bfarm_lieferengpass2026}, which covers the same market as our largest manufacturer dataset, and count as shortages the reported supply interruptions expected to last more than two weeks, the supply-side case of the BfArM definition~\cite{bfarm_lieferengpass_definition}. We then examine which characteristics of the disclosed supply base, such as the number of manufacturers and producer countries or dependence on specific countries, are associated with these shortages. Note that EU-wide shortage data are neither complete nor comparable, since member states apply their own definitions and reporting rules~\cite{eca_2025_shortages}, and the medicines affected vary across countries~\cite{oecd2024securing}. Third, for antibiotics, the only group of critical medicines with dedicated customs codes, we measure how far EU member states draw on the same suppliers and use a global trade network model to estimate their direct and indirect exposure to a hypothetical halt in exports from China and India, and ask whether this exposure can help explain the link between geographic dependence and shortage risk.

\section{Results}

\subsection{Data overview}
We consider 299 ATC codes on the Union list of critical medicines (EU list) and 540 on the WHO Model List of Essential Medicines (WHO EML), 187 of which are on both lists. Both lists are dominated by anti-infectives (30\% and 27\% of codes) and antineoplastic and immunomodulating agents (21\% and 12\%; Supplementary Figure~\ref{fig:treemap_chapters}). The datasets differ in which production steps they record (Table~\ref{tab:datasets}; Methods): step~1, API manufacture, and step~2, finished-product manufacture and batch release; key starting materials are not covered. 
The four main datasets together identify manufacturers for 94.6\% of the critical and 84.8\% of the essential medicines, and at least one API manufacturer for 87.6\% and 76.3\%; the German register is by far the largest (Table~\ref{tab:datasets}). The lower coverage for essential medicines reflects the global scope of the WHO Essential Medicines List, most of these essential medicines without an identified manufacturer are not marketed in the EU, so they do not appear in European registers. Across all entries, 82.5\% lie in the EU/EEA and 12.4\% in China and India (Supplementary section ~\ref{si:dataoverview}). These numbers differ across production steps: among API entries, India is the largest single country (23.8\%), and China and India together account for 34.2\% against 54.0\% for the EU/EEA, whereas 98.6\% of step-2 entries lie in the EU/EEA and only 0.1\% in China and India. Registers that list mainly finished-product sites therefore understate the dependence on China and India.

\begin{table}[htbp]
\centering
\footnotesize
\caption{Manufacturer datasets: steps covered, size and coverage. Entries are distinct combinations of ATC code, manufacturer (by name) and country, pooled over both lists; the combined row sums entries but counts each manufacturer and country once. Coverage: number (share) of each list's ATC codes with at least one entry. Step~1, API manufacture; step~2, finished-product manufacture and batch release (EPARs list API manufacturers mainly for biologics). CEP entries are certificate holders, located by their address, which need not be the manufacturing site. 
}
\label{tab:datasets}
\setlength{\tabcolsep}{4pt}
\begin{tabular}{llrrrrr}
\toprule
Dataset & Steps & Entries & Manufacturers & Countries & \shortstack[r]{EU list\\(299 codes)} & \shortstack[r]{WHO EML\\(540 codes)} \\
\midrule
Germany (BfArM)   & 1, 2 & 11,145 & 3,196 & 53 & 247 (82.6\%) & 398 (73.7\%) \\
EPAR (EMA)        & 1, 2 &    547 &   335 & 32 &  51 (17.1\%) & 103 (19.1\%) \\
EudraGMDP         & 1    &  1,399 &   422 & 35 & 200 (66.9\%) & 301 (55.7\%) \\
CEP (EDQM)        & 1    &    503 &   309 & 29 &  79 (26.4\%) &  65 (12.0\%) \\
\midrule
Combined (four datasets)       &      & 13,594 & 4,066 & 53 & 283 (94.6\%) & 458 (84.8\%) \\
\bottomrule
\end{tabular}
\end{table}

\subsection{Single-source medicines and alternative capacity}

Counts of manufacturing countries and sites differ across datasets but show moderate positive correlations. Because the datasets cover different parts of the supply base by design, they differ systematically in absolute counts (Supplementary Figure~\ref{fig:plots_by_source}); we therefore report rank (Spearman, $\rho$) and linear (Pearson, $r$) correlations, which measure whether medicines with more sites or countries in one dataset also have more in another. Among the German, EudraGMDP and CEP data, the Spearman correlation of the number of manufacturing countries per ATC code ranges from 0.31 to 0.43 for critical medicines and from 0.27 to 0.44 for essential medicines (Pearson: 0.29--0.43 and 0.26--0.43), with the highest values between the German and CEP data ($\rho = 0.43$, $r = 0.43$, $n = 70$, and $\rho = 0.44$, $r = 0.43$, $n = 60$, respectively). For the number of manufacturing sites, it ranges from 0.28 to 0.50 for critical and from 0.33 to 0.53 for essential medicines (Pearson: 0.28--0.59 and 0.29--0.60); the highest Pearson values largely reflect a single medicine with many sites in both datasets (without paclitaxel, they fall to $r = 0.51$ and $0.52$). All these correlations are significant ($p < 0.05$), whereas those involving the EPAR data, which overlap with the other datasets in only 8--43 critical and 6--99 essential ATC codes, mostly do not reach statistical significance (Supplementary Table~\ref{tab:dataset_correlations}).

Pooled across the four datasets, most medicines have a broad disclosed supply base: of the 283 critical and 458 essential medicines with at least one disclosed site, 72.1\% and 70.5\% have more than three manufacturing countries and 90.1\% and 83.8\% more than three sites (median 14 and 14.5 sites), respectively. A single country is found for 3.9\% and 11.6\%, and a single site for 2.1\% and 6.3\% (Supplementary Section~\ref{si:dataoverview}).

Restricting the pooled data to API sites wherever a dataset discloses them, we identify 34 critical medicines, 59 on the WHO EML with a single disclosed API manufacturer, 19 of which overlap (Supplementary Tables~\ref{tab:single_source_EU} and~\ref{tab:single_source_WHO}). Of these, 16, 40 and 9, respectively, are small molecules (including peptides) and the rest biologics. Because a single disclosed source may reflect either genuinely limited supply or incomplete disclosure, we searched US regulatory records for manufacturers approved or registered to supply the US market (Methods).

Such alternatives exist for 16 of the 34 critical medicines (47\%), 35 of the 59 essential medicines (59\%) and 11 of the 19 on both lists (58\%; Table~\ref{tab:single_source}), but the pattern differs by product type. Most small molecules with an active US Drug Master File (DMF) have at least one further API manufacturer, so their single European source reflects the European supplier base. However, 73--87\% of the located alternatives are in China or India, and an alternative elsewhere exists for only 6 of the 16 critical and 16 of the 40 essential small molecules. Most critical biologics, by contrast, have no US alternative (14 of 18): the US product comes from the same manufacturer or there is none, so for them the dependency appears genuine.

\begin{table}[tbph]
  \centering
\footnotesize
  \caption{Classification of single-source medicines according to US regulatory records and medicine lists. Small molecules include peptides. An alternative is a manufacturer that is approved or registered for the US market according to the corresponding Drug Master File (DMF), which is not disclosed in the European registers. \textsuperscript{a}At least one alternative with a known location lies outside China and India. \textsuperscript{b}Share of distinct alternative DMF holders with a known location whose known sites are all in China or India.}
  \label{tab:single_source}
  \begin{tabular}{lccc}
    \toprule
     & EU critical & WHO EML & Both lists \\
    \midrule
    Single-source medicines & 34 & 59 & 19 \\
    \addlinespace
    Small molecules & 16 & 40 & 9 \\
    \quad Active US DMF & 15 & 32 & 9 \\
    \quad\quad Alternative DMF holder & 12 & 29 & 7 \\
    \quad\quad\quad Alternative outside China and India\textsuperscript{a} & 6 & 16 & 2 \\
    \quad\quad EU manufacturer is the only holder & 3 & 3 & 2 \\
    \quad US product, API manufacturer not identified & 1 & 2 & 0 \\
    \quad No US product & 0 & 6 & 0 \\
    \addlinespace
    Biologics & 18 & 19 & 10 \\
    \quad Alternative US manufacturer & 4 & 6 & 4 \\
    \quad Same manufacturer as in the EU only & 12 & 11 & 6 \\
    \quad No US product & 2 & 2 & 0 \\
    \midrule
    With a US alternative & 16 (47\%) & 35 (59\%) & 11 (58\%) \\
    Located alternatives in China or India\textsuperscript{b} & 74\% & 73\% & 87\% \\
    \bottomrule
  \end{tabular}
\end{table}

\subsection{Geographic concentration of API production}

To quantify concentration beyond single sourcing, we computed a country-level Herfindahl--Hirschman Index (HHI) for each ATC code in each dataset, using API sites where a dataset discloses them (Methods). How concentrated a medicine appears depends on the dataset: all sites lie in a single country (HHI = 10,000) for 43\% of the critical medicines covered by EPAR, 40\% of those in EudraGMDP, 19\% of those in the German register and 10\% of those with CEP holders, with the same ordering for the essential medicines (Supplementary Section~\ref{si:concentration}).

\begin{figure}[htbp]
  \centering
  \begin{subfigure}{\textwidth}
    \centering
    \includegraphics[width=\textwidth]{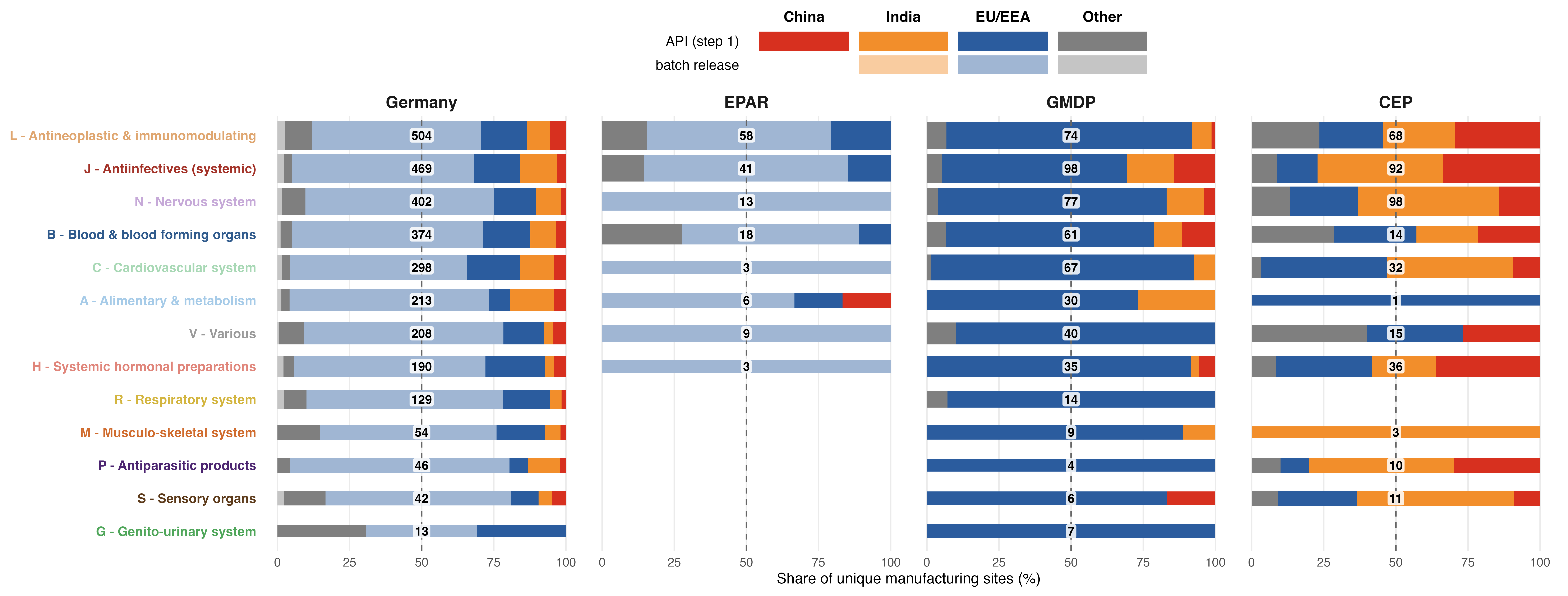}
    \caption*{Critical medicines (EU Union list)}
    \label{fig:manufacturing_sites_by_chapter_country_group_source}
  \end{subfigure}

  \vspace{1em}

  \begin{subfigure}{\textwidth}
    \centering
    \includegraphics[width=\textwidth]{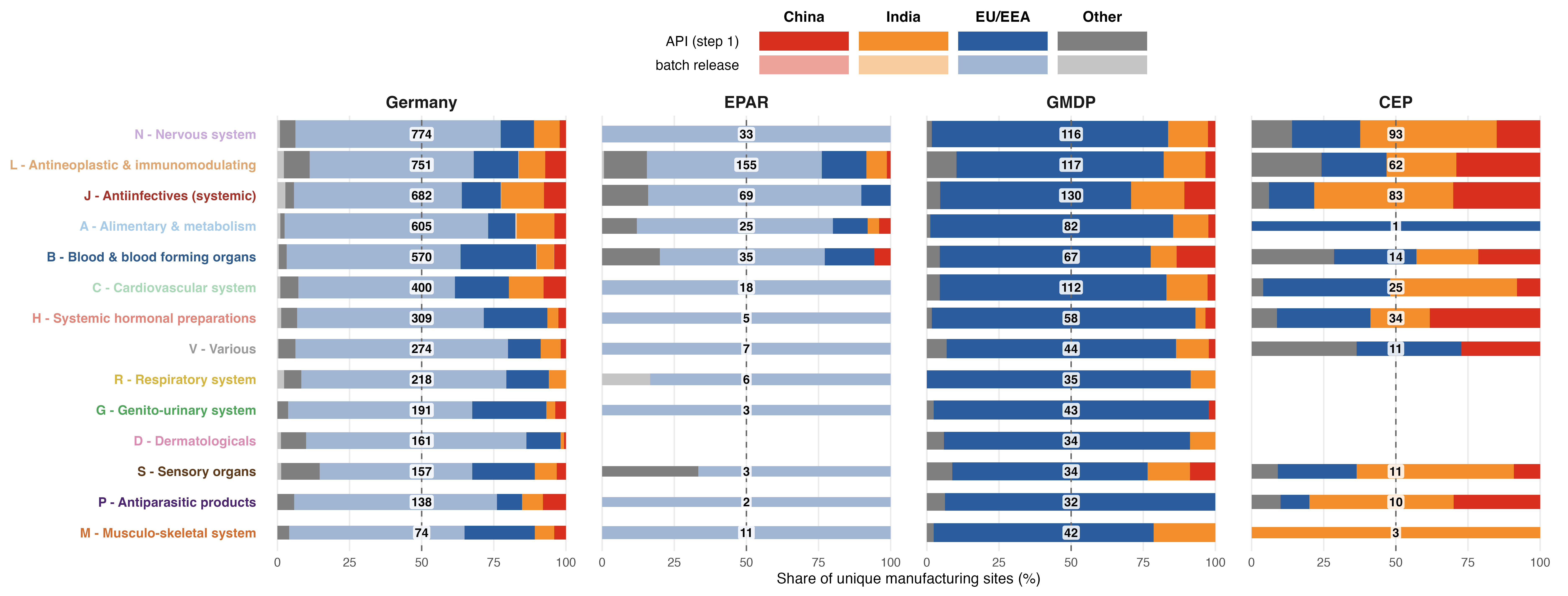}
    \caption*{Essential medicines (WHO EML)}
    \label{fig:manufacturing_sites_by_chapter_country_group_sourceWHO}
  \end{subfigure}

\caption{Share of unique manufacturing sites by ATC chapter and country group (China, India, EU/EEA, Other) for (a) critical medicines (EU Union list) and (b) essential medicines (WHO EML), by dataset. Dark shades: API (step 1) sites; light shades: finished-product manufacture and batch release (step 2). EudraGMDP and CEP list API sites only. Numbers give the total site count per chapter.}
  \label{fig:manufacturing_sites_by_chapter_country_group_source_combined}
\end{figure}

Where the sites lie depends on the production step (Figure~\ref{fig:manufacturing_sites_by_chapter_country_group_source_combined}). In the German data, EU/EEA sites dominate every ATC chapter when all sites are counted (69--90\% of sites per chapter), because almost all batch-release sites are European, whereas only 45\% (critical) and 46\% (essential medicines) of API sites are in the EU/EEA, and India and China account for 68\% and 72\% of the API sites outside it, a pattern not limited to particular chapters (Supplementary Section~\ref{si:concentration}). Differences between datasets are larger than those between chapters: India and China hold 63\% of the CEP entries (India 40\%, China 23\%), against 35--39\% of the German API entries and 14--15\% of the EudraGMDP entries, which lie mostly in the EU/EEA (81\%). API production is also more concentrated than batch release (Supplementary Section~\ref{si:concentration}).

\begin{figure}[htbp]
  \centering
  \includegraphics[width=0.85\textwidth]{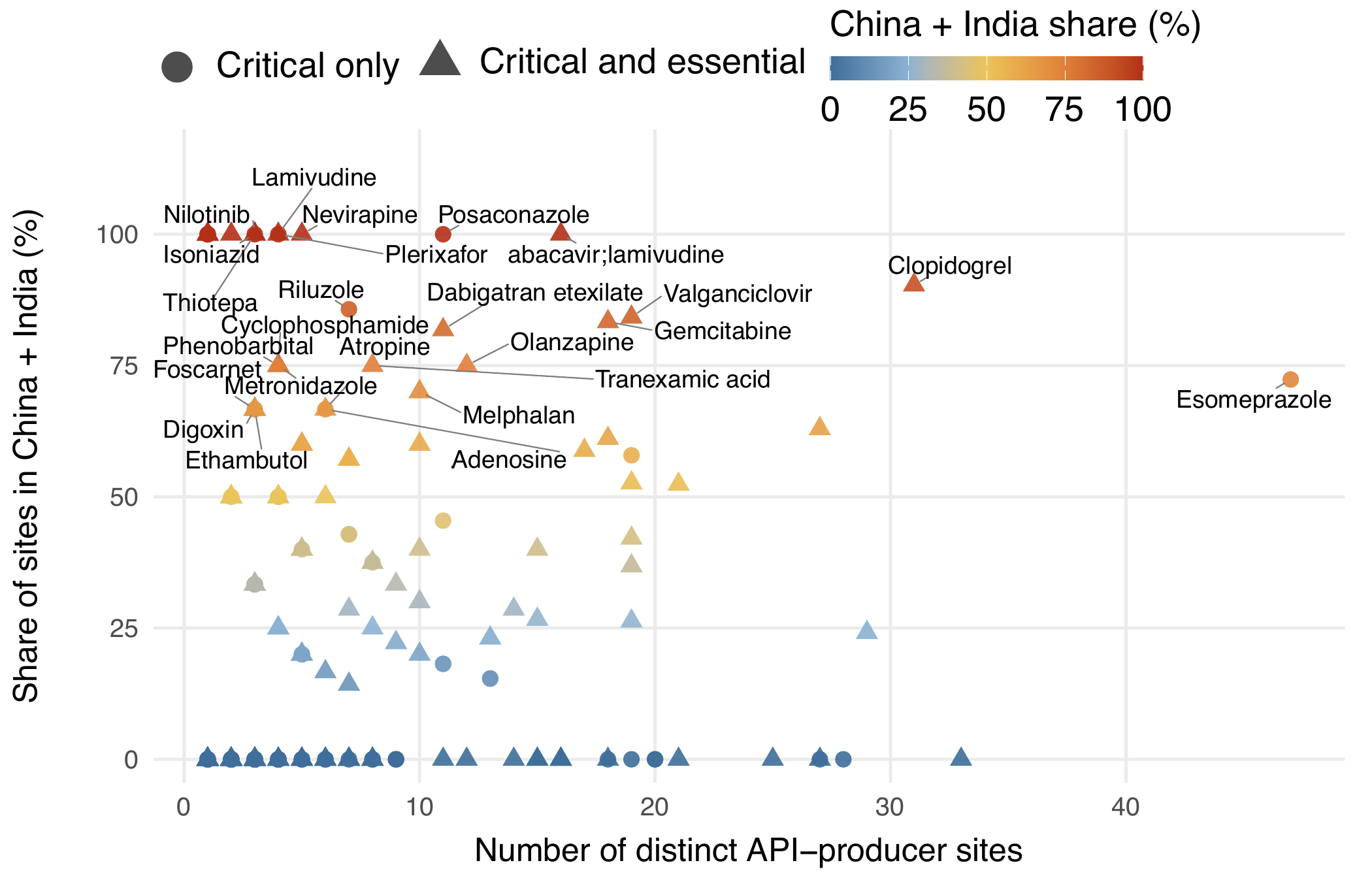}
  \caption{API-producer diversification for the critical medicines (EU Union list) in the German data. Each point is
  one substance; the x-axis gives the number of distinct API-producer sites (step-2 sites where no step-1 data exist), the y-axis the
  share of those sites located in China or India. Triangles mark substances that are also on the WHO EML.}
  \label{fig:api_diversification_germany}
\end{figure}

The aggregate shares hide how this dependence is distributed across substances (Figure~\ref{fig:api_diversification_germany}). In the German data, complete dependence on China and India occurs mainly among substances with few API sites, such as thalidomide and sirolimus (one site each) and isoniazid (three); in total, 16 critical and 25 essential medicines with API data rely exclusively on API sites in China or India. Substances with more API sites, however, are not more European: the China and India share rises with the number of API sites (Spearman's $\rho = 0.29$ for critical and $0.34$ for essential medicines), from 19\% for critical medicines with one or two API sites, three-quarters of which have none in China or India, to 42\% for those with more than ten. Widely sourced substances such as clopidogrel (31 API sites, 90\% in China or India) and esomeprazole (47 sites, 72\%) on the EU list, or metformin (35 sites, 83\%) on the WHO EML, depend largely on Asian API production. More API sites thus diversify the supply across manufacturers, but not necessarily across regions.

\subsection{Supply chain structure and shortage risks}
\label{sec:shortage-risk}

To test whether geographic dependence translates into shortages, we linked the manufacturer data, pooled across the four main datasets and comprising all disclosed sites from API manufacture to batch release (Table~\ref{tab:datasets}), to Germany's national shortage register~\cite{bfarm_lieferengpass2026}. 
In our model, we regress each medicine's cumulative shortage status (meaning whether at least one shortage was observed from January 2025 to September 2026) on the geography of its manufacturing base (the share of manufacturers in each region outside the EU/EEA) and on its breadth (the number of manufacturers, countries and regions), adjusting for ATC chapter and list membership (Methods).

For EU critical medicines (283 ATC codes, 36 (12.7\%) in shortage in the observation period), each 10 percentage-point increase in the share of manufacturers located in China was associated with a doubling of the odds of shortage (OR 2.10, 95\% CI 1.35--3.27, q=0.006; Table~\ref{tab:shortage_regional_v3}), where $q$ is the Bonferroni-adjusted threshold and significance means $q<0.05$. The India share pointed in the same direction but was not statistically significant (OR 1.40, 95\% CI 0.98--1.99, q=0.88), and none of the other regions were associated with shortage status. For the WHO EML (458 codes, 56 (12.2\%) in shortage), none of the regional shares was significantly associated with shortage status after multiple testing correction, including China (OR 1.59, 95\% CI 1.13–2.26, q = 0.052), India (OR 1.34, 95\% CI 0.99–1.83, q = 0.35) and non-EU Europe (OR 1.84, 95\% CI 0.95–3.58, q = 0.43). Pooling all codes on either list (562 codes, 66 (11.7\%) in shortage), the shares located in China (OR 1.68, 95\% CI 1.22--2.31, q=0.008), India (OR 1.37, 95\% CI 1.03--1.83, q=0.18) and non-EU Europe (OR 1.85, 95\% CI 1.08--3.17, q=0.16) were all positively associated with shortage status, but only the coefficient for China remained significantly different from zero after multiple testing adjustment. Across manufacturer datasets, the China odds ratios pointed in the same direction but reached significance only in this most complete dataset; with Germany's register alone or combined with EPAR authorisations, neither the China nor the India share was significantly associated with shortage status (Supplementary Tables~\ref{tab:si_shortage_regional}).

\begin{table}[htbp]
\centering
\footnotesize
\caption{Shortage status and the regional distribution and breadth of the manufacturing base: logistic regression with Bonferroni-corrected p-values for the regional shares. Shortage status from the BfArM register (reports attributed to increased demand excluded), for the EU Union list of critical medicines, the WHO Model List of Essential Medicines and all codes on either list. Regional shares are the share of a code's manufacturer entries (German register, EPAR, CEP and EudraGMDP combined) located in each region, per 10 percentage-point increase, with the EU/EEA as reference. Odds ratios with Wald 95\% confidence intervals. Statistical significance is assessed using a Bonferroni-adjusted (multiple testing) threshold for regional variables and using p-values for the other covariates at levels $^*$ ($<0.05$), $^{**}$ ($<0.01$), $^{***}$ ($<0.001$).}

\label{tab:shortage_regional_v3}
\begin{tabular}{@{}llll@{}}
\toprule
 & EU Union list & WHO EML & Either list \\
\midrule
\textit{Share of manufacturers in (per +10 pp):} & & & \\
\quad China & $2.10\ (1.35\text{--}3.27)^{**}$ & $1.59\ (1.13\text{--}2.26)$ & $1.68\ (1.22\text{--}2.31)^{**}$ \\
\quad India & $1.40\ (0.98\text{--}1.99)$ & $1.34\ (0.99\text{--}1.83)$ & $1.37\ (1.03\text{--}1.83)$ \\
\quad Other Asia \& Oceania & $0.96\ (0.42\text{--}2.22)$ & $1.42\ (0.81\text{--}2.47)$ & $1.38\ (0.82\text{--}2.32)$ \\
\quad North America & $1.17\ (0.50\text{--}2.72)$ & $1.17\ (0.49\text{--}2.78)$ & $1.34\ (0.71\text{--}2.53)$ \\
\quad Non-EU Europe & $1.57\ (0.69\text{--}3.59)$ & $1.84\ (0.95\text{--}3.58)$ & $1.85\ (1.08\text{--}3.17)$ \\
\quad Rest of world & $0.41\ (0.031\text{--}5.54)$ & $1.11\ (0.40\text{--}3.11)$ & $0.97\ (0.30\text{--}3.17)$ \\
\textit{Breadth of manufacturing base:} & & & \\
\quad N countries & $1.16\ (0.96\text{--}1.40)$ & $1.12\ (1.00\text{--}1.26)$ & $1.11\ (1.00\text{--}1.25)$ \\
\quad N regions & $0.81\ (0.45\text{--}1.45)$ & $0.64\ (0.42\text{--}0.98)^{*}$ & $0.70\ (0.47\text{--}1.06)$ \\
\quad log(1 + N manufacturer entries) & $0.92\ (0.34\text{--}2.47)$ & $1.47\ (0.82\text{--}2.62)$ & $1.45\ (0.83\text{--}2.53)$ \\
\midrule
\textit{Codes (shortages)} & 283 (36) & 458 (56) & 562 (66) \\
\textit{AUC / McFadden $R^2$} & 0.76 / 0.13 & 0.73 / 0.11 & 0.74 / 0.11 \\
\textit{Shortages per predictor} & 2.6 & 4.0 & 4.4 \\
\bottomrule
\multicolumn{4}{p{0.95\linewidth}}{\footnotesize Regional shares: $^{*}q<0.05$, $^{**}q<0.01$, $^{***}q<0.001$ (Bonferroni-corrected p-values). Other covariates: $^{*}p<0.05$, $^{**}p<0.01$, $^{***}p<0.001$ (unadjusted). Rest of world: Latin America and Africa. --: not included (constant within the sample). Either list: all ATC codes on the EU Union list or the WHO EML.
} 
 \\
\end{tabular}
\end{table}

The breadth of the manufacturing base was not associated with shortage status after correction: the number of manufacturer entries and the numbers of countries and regions were not statistically significantly associated with shortage status on any list (all q$\geq$0.59). Anti-infectives had lower odds of shortage than other ATC chapters, but not significantly after correction (WHO EML: OR 0.35, 95\% CI 0.14--0.87, q=0.33; EU list: OR 0.35, 95\% CI 0.11--1.16, q=1.00). In-sample, the models reached an AUC of 0.76 and 0.73 and explained a modest share of the variation in shortage status (McFadden's pseudo-$R^2$ 0.13 and 0.11); in 5-fold cross-validation the AUC fell to 0.61 and 0.63, so the models discriminate only weakly between medicines with and without a shortage. With 36 and 56 shortages for 14 predictors, the estimates are imprecise and at risk of overfitting; the size of the odds ratios indicates direction and relative magnitude rather than precise risk. Many other determinants of shortage (demand shocks, quality-control incidents, pricing, extreme weather events~\cite{lipori2025sterile}) remain unaccounted for because systematic data are unavailable.

\subsection{Trade-Based Risk Comparison}
\label{sec:trade-risk}

To better understand how dependencies on China or India can cause shortages of critical medicines in the EU, we consider a global trade network model.
Manufacturer datasets alone contain no information on trade relations or the volume of critical or essential medicine flows between producers and consumers. We therefore complement the register-based findings with bilateral trade data for 2024 from the BACI database to quantify the import dependency of EU member states. This analysis focuses on a subset of antibiotic products, specifically penicillins, tetracyclines, macrolides, and other antibiotics, whose trade can be identified through dedicated Harmonised System (HS) subheadings (Methods). We note that physical trade flows are broadly consistent with the CEP register, whose certificate holders are predominantly located outside the EEA (Supplementary Table~\ref{tab:cep_split} and Supplementary Figure~\ref{fig:cep_trade_scatter}).

EU member states draw on overlapping sets of suppliers. The mean pairwise cosine similarity between their sourcing profiles (Supplementary Figure~\ref{fig:cosine}) is 0.50 by value and 0.52 by volume, and a disruption at a dominant supplier would therefore affect many member states at the same time. Six of the 21 net-importing member states have a concentrated supplier base, with an HHI of import shares above 5,000, which corresponds to fewer than two equally sized suppliers (Supplementary Figure~\ref{fig:exposure_fragility}). Many other member states appear to be well diversified in terms of their supply base and could therefore be expected to be resilient to supply shocks originating from outside the EEA.

\begin{figure}[H]
  \centering
  \includegraphics[width=0.7\textwidth]{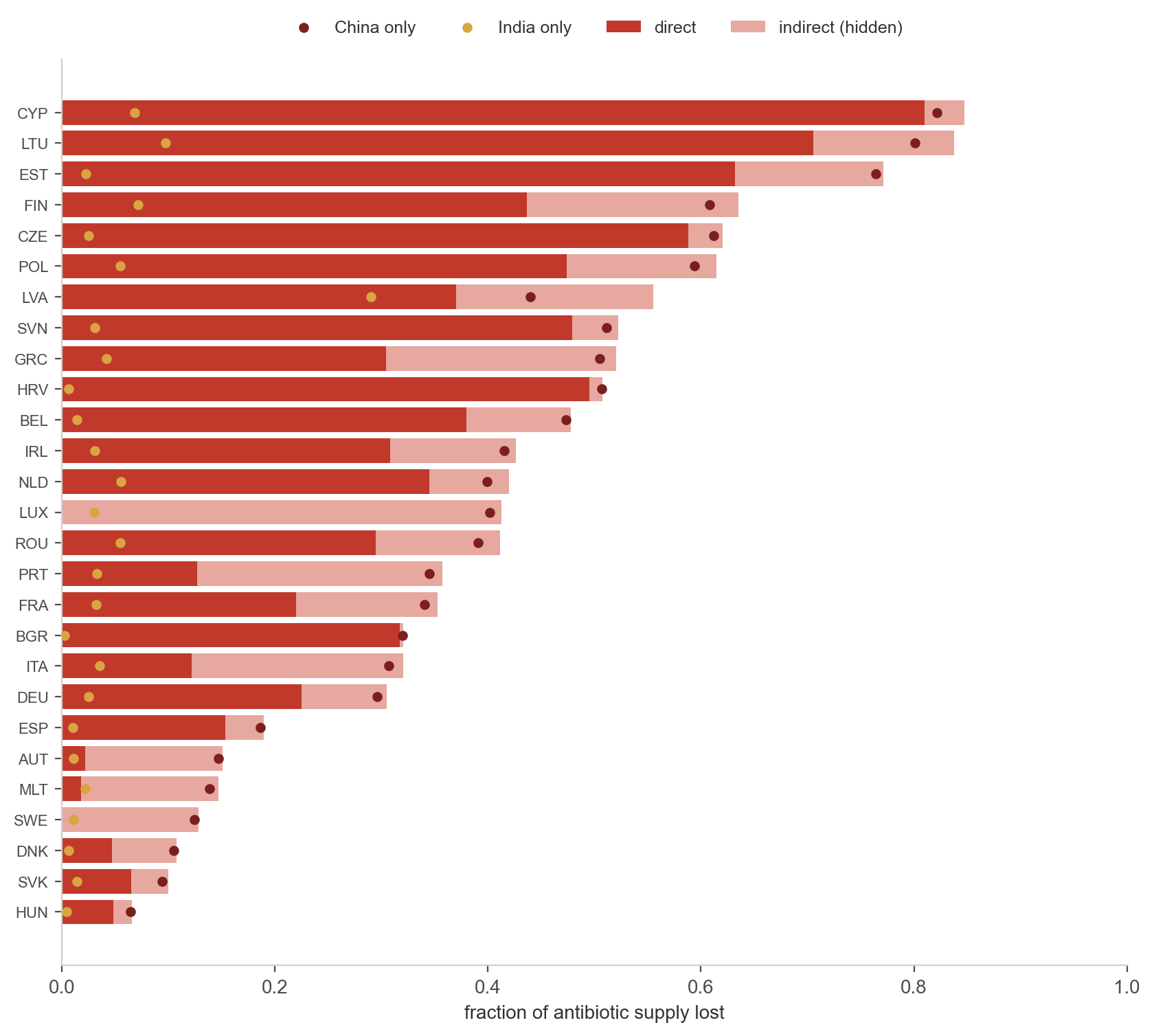}
  \caption{Exposure of EU-27 member states to a halt in Chinese and Indian antibiotic exports. Imports lost by volume, as a fraction of each member state's total antibiotic trade (imports plus exports), decomposed into direct losses (imports from China or India) and indirect losses (imports via intermediaries that themselves import from China or India). Markers indicate the losses under separate disruptions of Chinese and Indian exports. The mean loss across member states is 41\% by volume, driven predominantly by China; indirect pathways account for 28\% of the mean loss.}
  \label{fig:shock}
\end{figure}

However, the measure of supplier concentration does not take into account the effects of concentration that emerge in deeper tiers of the supply chain due to suppliers having overlapping suppliers. If all importers then source from the same region, this creates additional systemic risks that cannot be detected simply by looking at import diversification.
To estimate this effect, we evaluate a simulation model for simultaneous supply disruptions at the two dominant producers and how they spread through the global trade network. More concretely, if China and India stopped exporting and sourcing shares stayed fixed, EU member states would on average lose imports equal to 41\% of their total antibiotic trade by volume and 33\% by value (Figure~\ref{fig:shock}). Indirect losses, transmitted through intermediaries that themselves import from China and India, account for 28\% of this total by volume and 21\% by value.

The trade data thus show that member states rely on overlapping suppliers and that their imports traceable to China and India, directly or through intermediaries, equal on average 41\% of their antibiotic trade by volume, which provides a mechanism for the observed empirical association between shortage risk and geographic distribution of suppliers. This share is pooled over the four subheadings, which together cover penicillins, cephalosporins, macrolides, tetracyclines and aminoglycosides, among others. Fluoroquinolones, being synthetic, are classified elsewhere and are not included.

\section{Discussion}

Our analyses show that the supply of essential medicines is not only measurably concentrated, but that the location of manufacturers, rather than their number, is associated with shortage risk. A higher share of manufacturers located in China was associated with higher odds of a supply-related shortage among EU critical medicines and among all codes on either list, after accounting for the number of manufacturer entries, countries and regions; on the WHO EML the odds ratio pointed in the same direction but was not statistically significant  after multiple testing correction, and the association with the share from Indian manufacturers was weaker and not significant on any list. Trade data from an independent source point in the same direction: EU member states draw on overlapping supplier bases, meaning that even member states without direct import dependence on China or India have a substantial exposure to them via intermediate tiers.

Three features of these results are important to their interpretation. First, the China association depends on API-level data. National registers and EPARs list mainly finished-product and batch-release sites, which are almost all European and dilute the share of Asian producers; the association emerged only once CEP and EudraGMDP added API sites. India, although the largest single country among API entries, showed a weaker association. Dependence on India may itself partly reflect a dependence on China: Indian pharmaceutical companies procure almost 70\% of their APIs from China~\cite{chatterjee2020indian}, an upstream exposure of the kind our trade model quantifies for antibiotics, in which losses are driven predominantly by China. Second, the association is stronger on the EU list than on the WHO list. The EU list admits medicines in its \textit{at-risk} category only if their supply chain is judged vulnerable~\cite{ema_union_methodology_2023}, whereas the WHO list is selected on public-health criteria alone,
so the stronger EU estimates may partly reflect this selection, and the WHO estimates are the more conservative test. 
Third, the breadth of the manufacturing base was not consistently associated with shortage, so supplier counts and concentration indicators, such as those of the EMA methodology~\cite{ema_vulnerability_2025}, cannot serve as risk scores without validation against shortages.

The incomplete coverage of WHO EML medicines in our dataset can be explained as follows: Some high-income countries, such as Germany, may not use certain WHO EML medicines due to low demand (medicines on the list but not covered in the data include vaccines, fixed-dose combinations for malaria, TB and HIV, treatments for neglected tropical diseases, and simple products such as oral rehydration salts). Furthermore, some of these medicines may have been replaced by more modern alternatives.

Our findings partly agree with the literature on the causes of shortages, which usually attributes them, directly or indirectly, to economic viability pressures and reliance on single-source ingredients~\citep{pandey2025systematic,yi2026alleviate}. Our results qualify the second point: the number of disclosed suppliers was not associated with shortage status, whereas their location was. Economic viability, which we could not measure, may contribute to the geographic association, because low-priced generics are more prone to shortage~\cite{dave2018predictors} and a large part of generic API production is located in India~\cite{socal2023competition}. These vulnerabilities are not specific to Europe~\cite{miller2021vulnerability,ahlqvist2023supply}; in the United States, supply-chain disruptions increased at the onset of the COVID-19 pandemic~\citep{callaway2024drug}.
The clinical consequences of a shortage also differ between countries. If a shortage is announced, drug use shifts to suitable alternatives, if they are available. However, the size and duration of this shift can vary~\citep{pineda2025changes}, so the same supply concentration need not have the same clinical effect across member states. Because the sourcing geography associated with shortage risk is shaped by industrial and trade policy, a lasting response requires action beyond the health sector~\citep{chapman2022shortages}.

For medicines with a single source within the EU, most alternative suppliers authorized on the US market are located in China or India, so qualifying them for the EU market would largely add suppliers in China, the only country significantly associated with shortages in our models, and in India, which itself depends on Chinese APIs.
However, an alternative outside China and India exists for some single-source small molecules, for which diversification is possible with existing producers, while most single-source critical biologics have no alternative from the US and would require new production capacity.

Several limitations of the data and models should be acknowledged. Firstly, CEP and EudraGMDP certificates and US Drug Master Files show that a manufacturer is able to supply a market, not that it does (Methods). Secondly, the shortage data are a single, self-reported snapshot of the BfArM register (January 2025 -- September 2026) that does not distinguish genuine shortfalls from routine discontinuations. Thirdly, the shortage models do not control for product characteristics that affect both shortage risk and sourcing, such as generic status and price, and an ATC code with more authorised products has more opportunities to be reported as short; the association with China may partly reflect these factors. Country-level concentration is measured from counts of disclosed sites rather than production volumes, and the shortage outcome comes from the German register, so the associations describe the German market. Note that we applied a conservative Bonferroni correction to all the predictors in each model, and the number of observed shortages was small relative to the number of predictors. Therefore, estimates that were not significant, such as India's and China's shares on the WHO list, may indicate imprecision rather than a complete absence of association. Fourthly, some medicines may have substitutes with different active substances (ATC codes) for specific uses. For example, other antifungals can be used instead of posaconazole in some cases. Resolving this issue would require medicines to be mapped to their uses.  Finally, the shortage models are cross-sectional and show associations rather than causal effects. They are also unable to capture the acute shocks that directly affect production sites, the impact of which is exacerbated by the concentration that we document. When a medicine depends on a few sites, often in the same region, a geopolitical conflict~\cite{nea2025radioisotopes}, a hurricane, flood or wildfire~\cite{lipori2025sterile,oecd2024securing}, or a pandemic that halts production in a producing region~\cite{chatterjee2020indian,miller2021vulnerability} can interrupt its supply at once, and climate change is expected to make some of these hazards more frequent~\cite{ipcc2021spm}. Linking manufacturing sites to maps of flood, wildfire and conflict risk would identify the medicines most exposed to such shocks.

\section{Methods}
\subsection{Critical and essential medicines}

We use two lists of medicines that must be supplied without interruption. The European Commission, the Heads of Medicines Agencies and the EMA, together with the EMA's Medicine Shortages Steering Group (MSSG), compiled the Union list of critical medicines: active pharmaceutical ingredients (APIs) whose shortage would seriously harm patients across the EU and for which no adequate alternatives exist \cite{ema_critical_2023}. This designation obliges authorities to track where these substances are produced, monitor single-source supply, and act on identified risks, for example by encouraging diversification, maintaining stockpiles, or adapting procurement rules \cite{ema_critical_2023}. As a broader, global reference, we also use the WHO Model List of Essential Medicines (EML), which covers the medicines needed to meet a health system's priority needs \cite{who_eml}; we include the 540 ATC codes listed directly in the EML. We use both lists as they stood in October 2026.

\subsection{Manufacturing registers}

We used four manufacturer datasets. Table~\ref{tab:datasets} gives their size and their coverage of the two medicine lists. The European Medicines Agency publishes a European Public Assessment Report (EPAR) for each centrally authorised medicine (approved EU-wide by the European Commission on EMA recommendation), naming the manufacturers responsible for batch release and, mainly for biological medicines, the manufacturers of the active substance, together with their locations. A structured data table aggregating this information across all centrally authorised medicines is made publicly available by EMA and updated overnight \cite{ema_epar_data}. In June 2026, we collected all medicine reports and extracted the authorised manufacturers and their locations, linking each manufacturing site to its marketing authorisation holder (MAH); this allows identification of cases where the MAH is domiciled in the EU while the actual API manufacture occurs elsewhere. EPAR coverage is restricted to centrally authorised medicines, so nationally authorised products are not captured. The EPAR data comprise 547 entries (139 for step~1 and 408 for step~2) from 335 manufacturers in 32 countries and cover 51 critical and 103 essential medicines.

The German BfArM manufacturer register discloses, for each nationally authorised product, every manufacturing site and its role -- active-substance manufacture (\textit{Wirkstoffherstellung}) or finished-product manufacture and batch release (\textit{Hersteller/Endfreigabe}) -- together with the site's country. We kept these two roles and excluded marketing authorisation holders, distributors and local representatives. The German data comprise 11,145 entries (2,590 for step~1 and 8,555 for step~2) from 3,196 manufacturers in 53 countries and cover 247 critical and 398 essential medicines; at least one API producer is disclosed for 200 critical and 295 essential medicines.

EudraGMDP, the EU database of manufacturing authorisations and certificates of good manufacturing practice (GMP), lists the sites inspected and certified by EU/EEA authorities. In June 2026, we extracted all valid GMP certificates for active-substance manufacture and kept the sites certified for API production (chemical synthesis, extraction from natural sources, biological processes, sterile manufacture or physical processing; activity codes 3.1--3.4 and 3.5.1), excluding sites certified only for packaging or testing. The EudraGMDP data comprise 1,399 entries from 422 sites in 35 countries and cover 200 critical and 301 essential medicines; all are step-1 (API) sites. An EudraGMDP certificate shows that a site has been inspected for API manufacture, not that it currently supplies a given product.

The European Directorate for the Quality of Medicines \& HealthCare (EDQM) maintains a public database of Certificates of Suitability to the monographs of the European Pharmacopoeia (CEP), through which manufacturers of active pharmaceutical ingredients demonstrate that the quality of their substance is adequately controlled. For each certificate, the database records the substance name, the certificate holder, the certificate status and the manufacturing site(s) covered, and it is searchable and exportable via EDQM's public certification database \cite{edqm_cep_data}. In June 2026, we queried all published certificates and extracted the certificate holders, with the country of their address, and the manufacturing sites listed on each certificate. Our analyses use the certificate holder and its country, which need not be the country of the manufacturing site.
CEP certificate holders are not guaranteed to be the manufacturers actually supplying the EU market for a given product; they are only certified as capable of doing so.
As certificates carry no ATC code, we assigned ATC codes to the certified substances via DrugBank. The CEP data comprise 503 entries from 309 certificate holders in 29 countries and cover 79 critical and 65 essential medicines; we treat all certificate holders as step-1 (API) manufacturers.


We restricted all datasets to the critical and essential medicines described above and count entries as distinct combinations of ATC code, manufacturer and country. The manufacturing sites listed in EPARs and national registers reflect those approved at the time of the most recent variation and may not reflect the present supply configuration.

\subsection{Trade data}

Bilateral trade flows were obtained from the BACI database (2024 release) maintained by CEPII, which
reconciles the United Nations COMTRADE import and export declarations into a single value and quantity
for each exporter--importer--product triplet at the HS six-digit level. We restricted the analysis to the four HS-6 subheadings under heading 2941 that account for the vast majority of modern clinical and commercial antibiotic API trade:
294110 (penicillins), 294130 (tetracyclines), 294150 (erythromycin and macrolides) and 294190 (other
antibiotics, not elsewhere classified). We excluded 294120 (streptomycins) and 294140 (chloramphenicol) due to their negligible global trade volumes and strict regulatory restrictions in major markets. For each flow we retained both reported measures, trade value
(thousand USD) and net quantity (tonnes), giving $5{,}777$ bilateral flows among $200$ countries for
the year 2024; a net quantity is reported for $90\%$ of the flows, and volume shares are computed over
the flows with a reported quantity.

Antibiotics are the only therapeutic group of the critical-medicines list that maps onto dedicated
HS-6 lines. The remaining critical substances fall into broad ``other organic compound'' (e.g.\
294200) or ``other medicament'' (chapter~30) baskets that also contain many unrelated molecules, so
their trade cannot be isolated at the HS-6 level and the trade analysis is restricted to antibiotics.
Even within heading~2941, line 294190 is a residual category that also carries veterinary antibiotics
and synthesis intermediates such as 6-APA and 7-ACA, so per-line readings are more reliable than the
pooled one.

\subsection{US regulatory records}

To identify manufacturers approved or registered to supply the US market, we used three public FDA databases, accessed in 2026: the list of Drug Master Files (DMFs), the Purple Book and Drugs@FDA. The DMF list gives each DMF's holder, subject and status. Type~II DMFs are filed by manufacturers of drug substances and drug products to support US marketing applications, and we used the active Type~II DMFs for each active substance. An active DMF shows that a manufacturer can supply the US market, not that it does. The Purple Book lists licensed biological products and their license holders, and Drugs@FDA lists approved drug products with their applicants and marketing status.

\subsection{Single-source medicines and US alternatives}

We defined a medicine as single-source if at least one step-1 manufacturer is disclosed and all manufacturing sites retained by the step-1 priority rule, pooled across all four datasets, belong to one source. A source is a company in a given country: sites of one company in the same country count as a single source, whereas sites of one company in different countries, and affiliates registered under different names, count as separate sources. Company names were harmonised across registers by removing differences in case, punctuation, accents, legal-form suffixes and site numbers, and were compared on their first two remaining words.
We applied this definition to the EU list of critical medicines, the WHO EML and the codes on both lists.

For each single-source medicine, we searched the US databases in turn. An alternative manufacturer is an active Type~II DMF holder for the same substance other than the EU manufacturer or, for biologics without a DMF, a Purple Book license holder for a product with the same active substance. Where neither database applied, we searched Drugs@FDA. Because the applicant named there need not be the API manufacturer, a Drugs@FDA product was recorded as a US product whose API manufacturer is not identified, not as an alternative. Products discontinued in the US were treated as absent. Each medicine was thus assigned to one of four classes: alternative manufacturer, same manufacturer only, US product with unidentified API manufacturer, or no US product (Table~\ref{tab:single_source}).

Matches were made on substance names derived from the ATC codes. We manually reviewed all records outside the DMF list, including medicines without a US match, and accepted only products with the same active substance as the ATC code, excluding, for example, combination vaccines matched to monovalent codes and related substances with a different ATC code. Thirteen records required verification or correction. Vaccines, which have no DMFs and were therefore matched in the Purple Book, are compared with the other medicines in Supplementary Section~\ref{si:singlesource}.

We assigned each alternative manufacturer to the country or countries of its manufacturing sites where these could be identified, and excluded manufacturers without an identifiable location from location shares. A manufacturer with sites in several countries counts as located in China or India only if all its known sites are there, and a medicine has an alternative outside China and India if at least one of its located alternatives lies elsewhere.

\subsection{Analysis}
Data for all four sources -- EPAR (EMA), the German BfArM manufacturer register, EDQM's CEP certificate database, and the EudraGMDP database of GMP certificates -- were obtained via automated web scraping of the respective publicly available online sources. Records were then restricted to two sets of medicines: critical medicines, defined as the active pharmaceutical ingredients on the EMA/MSSG Union list of critical medicines (ATC level~5) \cite{ema_critical_2023}, and essential medicines, defined as the 540 ATC codes listed in the WHO Model List of Essential Medicines \cite{who_eml} (535 at ATC level~5 and 5 at level~4; critical-medicine codes that fall under one of these level-4 codes were also counted as essential). CEP certificates carry no ATC code, so we assigned ATC codes to the certified substances via DrugBank. In the German register, we kept only entries with a manufacturing role (active-substance manufacture, or manufacture and batch release) and excluded marketing authorisation holders, distributors, and local representatives. From EudraGMDP, we used valid GMP certificates for active-substance manufacture and kept only sites certified for API production (chemical synthesis, extraction from natural sources, biological processes, sterile manufacture or physical processing; activity codes 3.1--3.4 and 3.5.1), excluding sites certified only for packaging or testing. All subsequent analyses were performed at the ATC level~5 (active-substance) code level; results are reported per unique ATC code rather than per branded product.

For the Herfindahl--Hirschman Index (HHI) analysis, we restricted the data to active-substance (API) manufacturing sites wherever possible. For Germany and EPAR, both of which distinguish active-substance manufacture (step~1) from batch release/finished-product manufacture (step~2), we used step~1 records for any ATC code with at least one disclosed step~1 manufacturer, and fell back to step~2 records only for codes with no step~1 disclosure at all. EudraGMDP (API certificates) and CEP (certificates held by API manufacturers) contain only step~1 manufacturers. 

For each ATC code and source, the country-level HHI was computed as
\begin{equation}
  \mathrm{HHI} = \sum_{i=1}^{n} s_i^2 \times 10\,000,
  \label{eq:hhi}
\end{equation}
where $s_i$ is the share of manufacturing sites located in country $i$ (out of $n$ countries with at least one disclosed manufacturing site for that ATC code), so that HHI ranges from close to 0 (many countries, evenly distributed) to 10\,000 (a single supplying country). 

To compare datasets, we correlated the number of manufacturing countries and of manufacturing sites per ATC code between each pair of datasets, over the ATC codes covered by both, using Spearman and Pearson correlations.

To test whether the geography and breadth of the supply base relate to real-world shortages, we merged the manufacturer data with Germany's national shortage register~\cite{bfarm_lieferengpass2026}: all 739 reports of shortages starting between January 2025 and September 2026, downloaded on 9 September 2026. The BfArM defines a shortage as an interruption of the usual supply expected to last more than two weeks, or a marked increase in demand that cannot be adequately met~\cite{bfarm_lieferengpass_definition}. An ATC code was classified as in shortage if it appeared in at least one report; reports attributed to increased demand (\textit{Erh\"ohte Nachfrage}) were excluded, so that the outcome reflects supply-side disruptions.
An increase in demand that supply cannot meet may also reveal limited production capacity, so this choice may miss some supply-related shortages. A report listing several ATC codes counts for each of them. Reports that could not be matched to an individual ATC level-5 code were excluded (21 referenced only an ATC level-4 category, and 16 carried no ATC code at all).

For each code, we derived the predictors from all disclosed manufacturing sites, without the step-1 priority rule used for the HHI, after removing duplicate records. Entries are counted per register, without harmonising company names across registers. The predictors are the share $p_i^{r}$ of a code's manufacturer entries located in region $r \in \{$China, India, other Asia and Oceania, North America, non-EU Europe, rest of the world (Latin America and Africa)$\}$, with the EU/EEA as reference category; the number of distinct manufacturing countries $c_i$; the number of distinct regions $g_i$; and the number of manufacturer entries $m_i$. All models also include a vector $\mathbf{z}_i$ of indicators for four ATC chapters (anti-infectives, J; antineoplastic and immunomodulating agents, L; alimentary tract and metabolism, A; cardiovascular system, C; reference: all other chapters) and for list membership. The regional model, shown in the main text, is
\begin{equation}
\mathrm{logit}\,P(\text{shortage}_i = 1) = \beta_0 + \sum_{r} \gamma_r \, p_i^{r} + \beta_1 c_i + \beta_2 g_i + \beta_3 \log(1 + m_i) + \boldsymbol{\delta}^{\top}\mathbf{z}_i .
\label{eq:logit_regional}
\end{equation}
In a pooled model, the combined share of China and India replaces the regional shares,
\begin{equation}
\mathrm{logit}\,P(\text{shortage}_i = 1) = \beta_0 + \gamma \, p_i^{\mathrm{CN,IN}} + \beta_1 c_i + \beta_2 g_i + \beta_3 \log(1 + m_i) + \boldsymbol{\delta}^{\top}\mathbf{z}_i .
\label{eq:logit_pooled}
\end{equation}

We computed the predictors from three manufacturer databases: V1, Germany's register alone; V2, Germany pooled with EPAR; and V3, Germany pooled with EPAR, CEP certificate holders and EudraGMDP-certified API sites, the dataset shown in the main text. We fit each specification on three sets of medicines: the EU Union list of critical medicines (V1/V2/V3: 247/255/283 codes with disclosed manufacturers); the WHO Model List of Essential Medicines, based on the 540 ATC codes listed directly in the EML, to test whether the results depend on how ``critical'' is defined (398/402/458 codes); and the codes present on both lists, to separate the effect of the list definition from the effect of the additional medicines (155/156/179 codes). The main text also reports V3 for all codes on either list (562 codes). 

Indicators that are constant within a set of medicines (such as list membership within its own list) were left out of that model, and terms affected by quasi-complete separation (almost no code with a manufacturer in that region in shortage) are reported as not estimable. We report odds ratios with Wald 95\% confidence intervals and Wald tests, with regional shares scaled per 10 percentage points, together with McFadden's pseudo-$R^2$, the AUC in-sample and in 5-fold cross-validation, and the number of shortages per predictor. To account for multiple testing, we applied a Bonferroni correction within each model, multiplying each Wald p-value by the number of predictors in the model (capped at 1); we report these corrected p-values as q, and significance statements and stars refer to them. 

\subsubsection{Trade-based supply risk}

All trade measures are built from the sourcing-share matrix $S$. For each importer $i$, $S_{ij}$ is
the share of $i$'s antibiotic imports that come from exporter $j$,
\begin{equation}
  S_{ij} = \frac{\text{imports of $i$ from $j$}}{\text{total imports of $i$}}, \qquad \sum_j S_{ij}=1 ,
\end{equation}
pooled over the four HS-6 lines and computed separately for value and for volume.
For each exporting country we compute two shares: its share of CEP holders and its share of EU-27 antibiotic import volume. CEP holders are counted from valid certificates for substances in the four HS subheadings, once per holder and country, and are located by the holder's address, which may be a headquarters or trading company rather than the manufacturing site. Import volume is summed over the 27 member states. Shares are computed within each partner group (all partners, $n=104$; EU-27 partners, $n=27$; non-EU partners, $n=77$), and a country that appears in only one of the two sources enters with a share of zero in the other. We report Spearman rank correlations between the two shares. Because both sets of shares sum to one, their mean difference is zero by construction; as a measure of agreement we therefore report $D=\tfrac{1}{2}\sum_j \lvert c_j - v_j\rvert$, where $c_j$ and $v_j$ are exporter $j$'s shares of CEP holders and of import volume. $D$ is the share of the total that would have to move between countries for the two distributions to match, from 0 (identical) to 1 (no overlap).

Each importer is the corresponding row of $S$. We $L_2$-normalise the rows and take the cosine matrix
$C=\hat{S}\hat{S}^{\top}$, so that $C_{ab}\in[0,1]$ is the cosine similarity between the sourcing
profiles of countries $a$ and $b$; the reported value is the mean of $C$ over the distinct EU-27 pairs.
To test whether this exceeds what supplier concentration alone would produce, we compare it to a null model in which each member state keeps its sorted import shares (its concentration profile) but the suppliers receiving them are redrawn without replacement, with probability proportional to each exporter's global export share and excluding the country itself. Over $N=1{,}000$ draws, $p$ is the share of draws with a mean cosine at least as high as observed. The observed mean is above the null for value (observed $0.50$, null mean
$0.39$, $p\approx0.02$) and close to it for volume (observed $0.52$, null mean $0.52$, $p\approx0.50$).

For each country we measure import exposure, the share of imports in its total antibiotic trade,
\begin{equation} e_i=\frac{\mathrm{imports}_i}{\mathrm{imports}_i+\mathrm{exports}_i}, \end{equation}
pooled over the four lines, so that $e_i=0$ for a country that only exports, $e_i=1$ for one that only imports, and $e_i<0.5$ for a net exporter.

The concentration of a country's supplier base is the Herfindahl--Hirschman Index of its import shares, $\mathrm{HHI}_i=10{,}000\sum_j S_{ij}^2$, scaled as the register-based index in Eq.~(1), so that it ranges from near 0 for a fully diversified base to 10,000 for a single supplier. The ratio $10{,}000/\mathrm{HHI}_i$ is the number of equally sized suppliers that would produce the same concentration, so $\mathrm{HHI}_i>5{,}000$ corresponds to fewer than two. The fragility map plots $e_i$ against $\mathrm{HHI}_i$, both by volume, with thresholds of 0.5 for import exposure and 5,000 for concentration, and marker size proportional to the country's total antibiotic import volume.

We ask how much of a country's antibiotic imports originates, directly or through intermediaries, in a set of exporting countries  $T$. 
Let
\begin{equation}
a_i \;=\; \sum_{j \in T} S_{ij}
\end{equation}
be the share of $i$'s imports bought directly from $T$. Propagation beyond this
direct term requires an assumption about how much of what a country ships onward
draws on what it has imported, which trade data do not record. We therefore use trade shares only. Of country $i$'s total antibiotic trade, the share $e_i$ is attributed to its imports, and so to their origins, and the share $1-e_i$ to country $i$ itself, a part that the shock does not reach. Exports are assumed to carry this origin mix, so that a share $e_i$ of each country's exports consists of re-exported imports. The share of $i$'s trade attributed to imports from $k$ is then
\begin{equation} P=\mathrm{diag}(e)\,S. \end{equation}

Writing $P$ and $a$ restricted to the countries outside $T$, the share of each country's trade traced to $T$ solves
$x=\mathrm{diag}(e)\,a+Px$, i.e.
\begin{equation} x=(I-P)^{-1}\mathrm{diag}(e)\,a=\sum_{k=0}^{\infty}P^{k}\,\mathrm{diag}(e)\,a, \end{equation}
where the $k=0$ term, $e_ia_i$, is the direct share and each further term adds one round of intermediation.

The series converges: a country with exports has $e_i<1$, so its row of $P$ sums to less than one, and a country without exports ($e_i=1$) is imported from by no other country and so lies on no cycle of $P$; the spectral radius of $P$ is therefore below one.
The indirect, or hidden, component is $x_i-e_ia_i$.


We evaluate $T=\{\text{China}\}$, $T=\{\text{India}\}$ and $T=\{\text{China},\text{India}\}$, in value and in volume. EU-27 figures are unweighted means over member states, and the indirect share is the ratio of the mean indirect to the mean total component.

\section*{Data Availability}
All data used in this study are publicly available. Manufacturer data were collected via automated web scraping of the public online portals of the European Medicines Agency (European Public Assessment Reports, EPAR), the German Federal Institute for Drugs and Medical Devices (BfArM manufacturer register),
the European Directorate for the Quality of Medicines \& HealthCare (EDQM database of Certificates of Suitability, CEP) and the EudraGMDP database of GMP certificates. Shortage data were obtained from the BfArM register of reported supply shortages. The medicine lists are the EMA/MSSG Union list of critical medicines and the 24th WHO Model List of Essential Medicines. US regulatory records were obtained from the FDA's list of Drug Master Files, the Purple Book and Drugs@FDA; bilateral trade data from the BACI database (CEPII, 2024 release); and antibiotic consumption data from the ECDC Antimicrobial Consumption (AMC) database. The combined manufacturer datasets and the full analysis code are publicly available at \url{https://github.com/elmadervic/MedicationSupply}.

\section*{Code Availability}  Custom code for the analysis is publicly available at \url{https://github.com/elmadervic/MedicationSupply}.

\section*{Funding}
On behalf of the Supply Chain Intelligence Institute Austria (ASCII), we acknowledge financial support from the Austrian Federal Ministry for Economy, Energy and Tourism (BMWET) and the Federal State of Upper Austria.
\bibliographystyle{unsrt} 
\bibliography{references}

\newpage
\appendix
\setcounter{section}{0}
\renewcommand{\thesection}{S\arabic{section}}
\renewcommand{\theHsection}{S\arabic{section}} 

\setcounter{figure}{0}
\renewcommand{\thefigure}{S\arabic{figure}}
\renewcommand{\theHfigure}{S\arabic{figure}} 

\setcounter{table}{0}
\renewcommand{\thetable}{S\arabic{table}}
\renewcommand{\theHtable}{S\arabic{table}}

\section{Supplementary}

\subsection{Data overview}\label{si:dataoverview}

\begin{figure}[!htbp]
  \centering
  \includegraphics[width=0.7\textwidth]{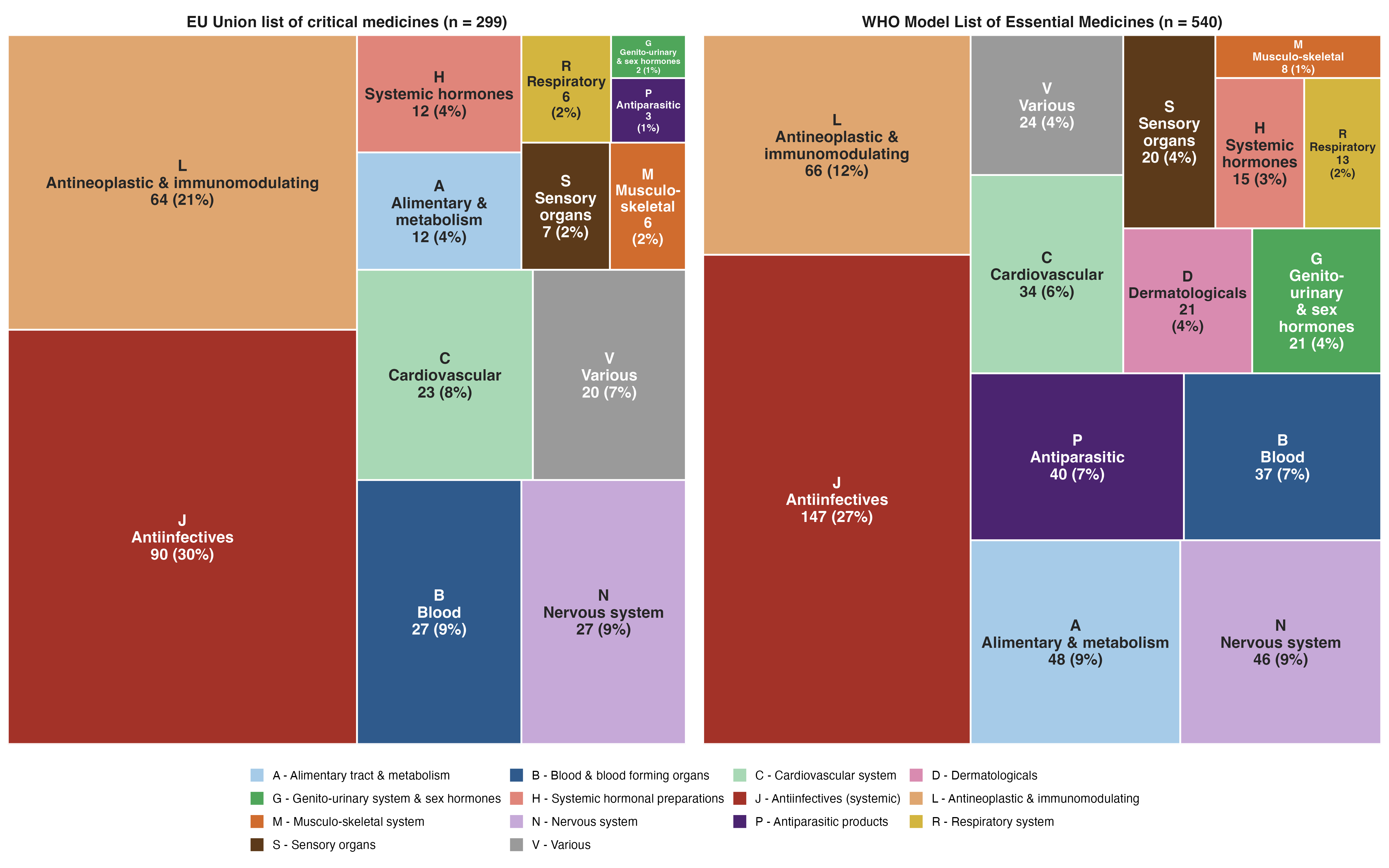}
  \caption{Distribution of ATC codes by ATC Level 1 therapeutic chapter in the EU Union list of critical medicines (left) and the WHO Model List of Essential Medicines (right). Tile area is proportional to the number of unique ATC codes per chapter; labels give each chapter's share of the list.}
  \label{fig:treemap_chapters}
\end{figure}

\begin{figure}[htbp]
  \centering
  \includegraphics[width=0.95\textwidth]{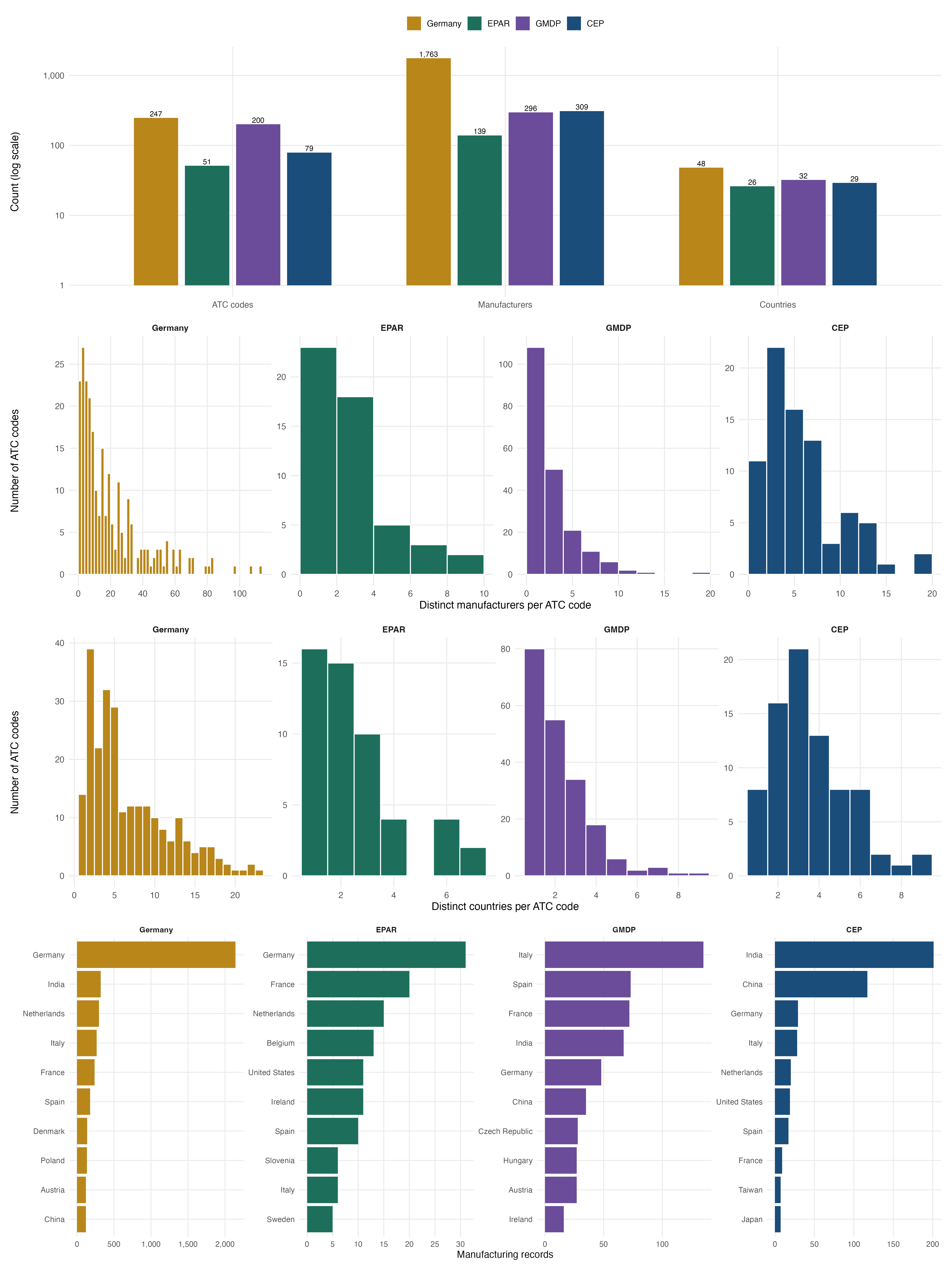}
\caption{Descriptive overview of the four main manufacturer datasets (Germany, EPAR, EudraGMDP, CEP) for the critical medicines (EU Union list): total number of ATC codes, manufacturers and countries (log scale); distribution of manufacturers and of countries per ATC code; and the ten countries with the most manufacturing records. Manufacturers are counted as in Table~\ref{tab:datasets}, but for this list only; Table~\ref{tab:datasets} pools both lists.}
  \label{fig:plots_by_source}
\end{figure}

Of the 187 ATC codes on both lists, 179 have manufacturers in at least one of the four main datasets. On the EU list, anti-infectives (30\%), antineoplastic and immunomodulating agents (21\%) and nervous system agents (9\%) together account for 60\% of the ATC codes, followed by blood and blood-forming organs (9\%) and cardiovascular agents (8\%). The WHO EML is more evenly spread: anti-infectives (27\%) and antineoplastic and immunomodulating agents (12\%) are followed by alimentary tract and metabolism and nervous system agents (9\%, about a quarter of which are antidiabetic agents, including seven insulins) and antiparasitic products (7\%), which carry far more weight than on the EU list (1\%) (Figure~\ref{fig:treemap_chapters}). Except for the EPAR data, every dataset covers a larger share of the critical than of the essential medicines (Table~\ref{tab:datasets}); Figure~\ref{fig:plots_by_source} summarises the four main datasets side by side for the critical medicines.

Of the 283 critical and 458 essential medicines with at least one disclosed site, 47.7\% and 49.1\% have more than five manufacturing countries and 11.3\% and 7.4\% exactly two; 79.9\% and 76.0\% have more than five manufacturing sites and 3.9\% and 4.8\% exactly two (interquartile range of sites 7--28 and 6--36).

The distribution of the manufacturing sites across countries is highly skewed. Pooling the entries of the four datasets and both lists (13,594 entries; a site listed in several datasets is counted once per dataset), Germany alone accounts for 36.0\% of the entries, followed by India (8.6\%), Italy (6.6\%), the Netherlands (5.1\%) and Spain (4.7\%). These five of the 53 countries account for 61.0\% of all entries (Gini coefficient across countries 0.76); sites in the EU/EEA account for 82.5\%, sites in India and China together for 12.4\%. The distribution is almost the same for the two lists (critical medicines: Germany 35.3\%, India 9.2\%, five largest countries 61.9\%, Gini 0.75; essential medicines: Germany 36.1\%, India 8.9\%, five largest countries 61.3\%, Gini 0.76). The weight of Germany partly reflects the size of the German register and the many German batch-release sites it lists. Among step-1 (API) entries, India is the largest country (23.8\%), followed by Italy (12.4\%), Germany (10.8\%) and China (10.4\%); among step-2 entries (German and EPAR data), 50.5\% of the sites are in Germany alone.

\subsection{Agreement between datasets and single-source medicines}\label{si:singlesource}

Table~\ref{tab:dataset_correlations} gives the Spearman correlations of the number of manufacturing countries and of manufacturing sites per ATC code between each pair of datasets; the main text reports those among the German, EudraGMDP and CEP data. Absolute counts differ systematically between datasets: for the critical medicines, the German register records many more manufacturers and more countries per ATC code than EPAR, EudraGMDP and CEP (Figure~\ref{fig:plots_by_source}), in line with its size (Table~\ref{tab:datasets}). Tables~\ref{tab:single_source_EU} and~\ref{tab:single_source_WHO} list the medicines with a single disclosed API manufacturer, with the country of that manufacturer; main-text Table~\ref{tab:single_source} classifies them against US regulatory records.

\begin{table}[htbp]
\centering
\caption{Spearman correlations between pairs of datasets of the number of manufacturing countries ($\rho$ countries) and manufacturing sites ($\rho$ sites) per ATC code, for critical and essential medicines. Each correlation uses the ATC codes covered by both datasets ($n$). A site is one manufacturer name in one country for an ATC code. All entries of a dataset are used, so the German and EPAR counts cover both production steps. $^{*}p < 0.05$, $^{**}p < 0.01$, $^{***}p < 0.001$.}
\label{tab:dataset_correlations}
\begin{tabular}{lrrrrrr}
\toprule
 & \multicolumn{3}{c}{Critical} & \multicolumn{3}{c}{Essential} \\
Pair of datasets & $n$ & $\rho$ countries & $\rho$ sites & $n$ & $\rho$ countries & $\rho$ sites \\
\midrule
German -- EPAR & 43 & 0.22 & 0.26 & 99 & 0.37$^{***}$ & 0.36$^{***}$ \\
German -- EudraGMDP & 172 & 0.35$^{***}$ & 0.38$^{***}$ & 248 & 0.27$^{***}$ & 0.33$^{***}$ \\
German -- CEP & 70 & 0.43$^{***}$ & 0.50$^{***}$ & 60 & 0.44$^{***}$ & 0.53$^{***}$ \\
EPAR -- EudraGMDP & 37 & -0.07 & -0.07 & 64 & 0.05 & 0.14 \\
EPAR -- CEP & 8 & 0.01 & 0.74$^{*}$ & 6 & -0.61 & 0.75 \\
EudraGMDP -- CEP & 71 & 0.31$^{**}$ & 0.28$^{*}$ & 57 & 0.43$^{***}$ & 0.34$^{**}$ \\
\bottomrule
\end{tabular}
\end{table}

\begin{table}[htbp]
\centering
\footnotesize
\caption{Single-source medicines on the EU Union list of critical medicines (34 ATC codes): medicines with exactly one API (active substance) manufacturer in the pooled German register (BfArM), EPAR, EudraGMDP and CEP data, with step-1 priority. Country: location of that manufacturer. $^{\dagger}$Also on the WHO EML (19 ATC codes).}
\label{tab:single_source_EU}
\begin{tabular}{lll}
\toprule
ATC code & Medicine & Country \\
\midrule
A12CC02 & Magnesium sulfate & Czech Republic \\
B02BD05 & Coagulation factor VII & Austria \\
B02BD07 & Coagulation factor XIII & Germany \\
B05AA02 & Other plasma protein fractions$^{\dagger}$ & Germany \\
C01CA26 & Ephedrine$^{\dagger}$ & Germany \\
H01BA01 & Vasopressin (argipressin) & Spain \\
J01GB06 & Amikacin$^{\dagger}$ & Italy \\
J01XB01 & Colistin$^{\dagger}$ & Denmark \\
J02AC05 & Isavuconazole & India \\
J04AB04 & Rifabutin$^{\dagger}$ & Italy \\
J04AK05 & Bedaquiline$^{\dagger}$ & Belgium \\
J06BB05 & Rabies immunoglobulin$^{\dagger}$ & Germany \\
J07AH09 & Meningococcus B, multicomponent vaccine$^{\dagger}$ & Sweden \\
J07AP03 & Typhoid, purified polysaccharide antigen$^{\dagger}$ & France \\
J07BA02 & Encephalitis, Japanese, inactivated, whole virus$^{\dagger}$ & United Kingdom \\
J07BH02 & Rota virus, pentavalent, live, reassorted$^{\dagger}$ & United States \\
J07BL01 & Yellow fever, live attenuated$^{\dagger}$ & France \\
J07CA01 & Diphtheria-poliomyelitis-tetanus & France \\
L01EE01 & Trametinib & Poland \\
L01EL01 & Ibrutinib$^{\dagger}$ & Belgium \\
L01FB01 & Inotuzumab ozogamicin & United States \\
L01FX17 & Sacituzumab govitecan & Italy \\
L01XB01 & Procarbazine$^{\dagger}$ & Italy \\
L01XJ01 & Vismodegib & Poland \\
L01XX24 & Pegaspargase$^{\dagger}$ & United States \\
L03AB11 & Peginterferon alfa-2a & Austria \\
L04AA03 & Antilymphocyte immunoglobulin (horse) & United States \\
L04AC02 & Basiliximab & France \\
N03AD01 & Ethosuximide$^{\dagger}$ & Netherlands \\
N07AA01 & Neostigmine$^{\dagger}$ & Austria \\
R03CC02 & Salbutamol & India \\
S01LA01 & Verteporfin & Germany \\
V03AF07 & Rasburicase$^{\dagger}$ & France \\
V04CF01 & Tuberculin$^{\dagger}$ & Denmark \\
\bottomrule
\end{tabular}
\end{table}

\begin{table}[htbp]
\centering
\footnotesize
\caption{Single-source medicines on the WHO EML only (40 ATC codes), defined as in Table~\ref{tab:single_source_EU}. Together with the 19 medicines marked there as also on the WHO EML, they make up the 59 single-source medicines on the WHO EML.}
\label{tab:single_source_WHO}
\begin{tabular}{lll}
\toprule
ATC code & Medicine & Country \\
\midrule
A02BA02 & Ranitidine & Spain \\
A04AD01 & Scopolamine & Australia \\
A10AB06 & Insulin glulisine & Germany \\
A10AE05 & Insulin detemir & Denmark \\
A11CC01 & Ergocalciferol & Czech Republic \\
A11GA01 & Ascorbic acid (vit C) & China \\
A11HA04 & Riboflavin (vit B2) & France \\
A12CB01 & Zinc sulfate & Germany \\
B03XA03 & Methoxy polyethylene glycol-epoetin beta & Germany \\
D05AX02 & Calcipotriol & Denmark \\
D08AC02 & Chlorhexidine & France \\
G02AD06 & Misoprostol & United Kingdom \\
J01GA01 & Streptomycin & Italy \\
J01GB14 & Plazomicin & Ireland \\
J04AB05 & Rifapentine & Italy \\
J04AD03 & Ethionamide & France \\
J04AK06 & Delamanid & Japan \\
J05AP01 & Ribavirin & Italy \\
J05AP08 & Sofosbuvir & Italy \\
J05AR10 & Lopinavir and ritonavir & India \\
J07AL01 & Pneumococcus, purified polysaccharides antigen & United States \\
J07AM01 & Tetanus toxoid & Poland \\
J07BB03 & Influenza, live attenuated & United Kingdom \\
J07BH01 & Rota virus, live attenuated & Belgium \\
J07BX04 & Dengue virus vaccines & Germany \\
N05AB02 & Fluphenazine & Italy \\
P01BC02 & Mefloquine & Italy \\
P01BD51 & Pyrimethamine, combinations & Italy \\
P01BE02 & Artemether & Italy \\
P01CA02 & Benznidazole & Spain \\
P01CB02 & Sodium stibogluconate & France \\
P01CC01 & Nifurtimox & Germany \\
P01CX02 & Suramin sodium & Germany \\
P02CA01 & Mebendazole & China \\
P02CE01 & Levamisole & Netherlands \\
P02DA01 & Niclosamide & Spain \\
R03AA01 & Epinephrine & Italy \\
R07AA02 & Natural phospholipids & Italy \\
V03AB09 & Dimercaprol & Germany \\
V08AC02 & Iotroxic acid & Germany \\
\bottomrule
\end{tabular}
\end{table}

\paragraph{Vaccines.} Vaccines (ATC J07) make up 27 of the 299 codes on the EU list (9\%) and 43 of the 540 on the WHO EML (8\%), but 6 of the 34 critical (18\%), 10 of the 59 essential (17\%) and 5 of the 19 overlapping single-source medicines (26\%; Table~\ref{tab:si_vaccines}). Only two datasets cover them: on the EU list, the German register has records for 25 vaccine codes (16 with step-1 records) and EPAR for 6 (all with step-1 records), whereas CEPs do not cover vaccines and the EudraGMDP API certificates in our data include none. The single-source status of vaccines therefore rests on two datasets, which partly explains why, among codes with a step-1 manufacturer, 30\% of the vaccines on the EU list are single-source, against 12\% of the other medicines (WHO EML: 48\% against 13\%). Vaccines have no Drug Master Files, so we searched the Purple Book for them. Only one of the six single-source vaccines on the EU list, the multicomponent meningococcus B vaccine, has a US alternative, and the WHO EML adds the dengue vaccine; most single-source vaccines are made by the same manufacturer in the US.

\begin{table}[htbp]
\centering
\footnotesize
\caption{Vaccines (ATC J07) and other medicines with a disclosed step-1 (API) manufacturer in the pooled data. Sources are companies in a given country (Methods). Vaccines have no Drug Master Files, so their US alternatives were searched in the Purple Book.}
\label{tab:si_vaccines}
\begin{tabular}{lrrrr}
\toprule
 & \multicolumn{2}{c}{EU Union list} & \multicolumn{2}{c}{WHO EML} \\
\cmidrule(lr){2-3} \cmidrule(lr){4-5}
 & Vaccines & Other & Vaccines & Other \\
\midrule
Codes with a step-1 manufacturer & 20 & 243 & 21 & 391 \\
Single-source & 6 (30\%) & 28 (12\%) & 10 (48\%) & 49 (13\%) \\
Median number of sources & 2.5 & 5 & 2 & 6 \\
Single-source with a US alternative & 1 & 15 & 2 & 33 \\
\bottomrule
\end{tabular}
\end{table}

\subsection{Concentration by dataset and ATC chapter}\label{si:concentration}

\begin{figure}[htbp]
  \centering
  \includegraphics[width=\textwidth]{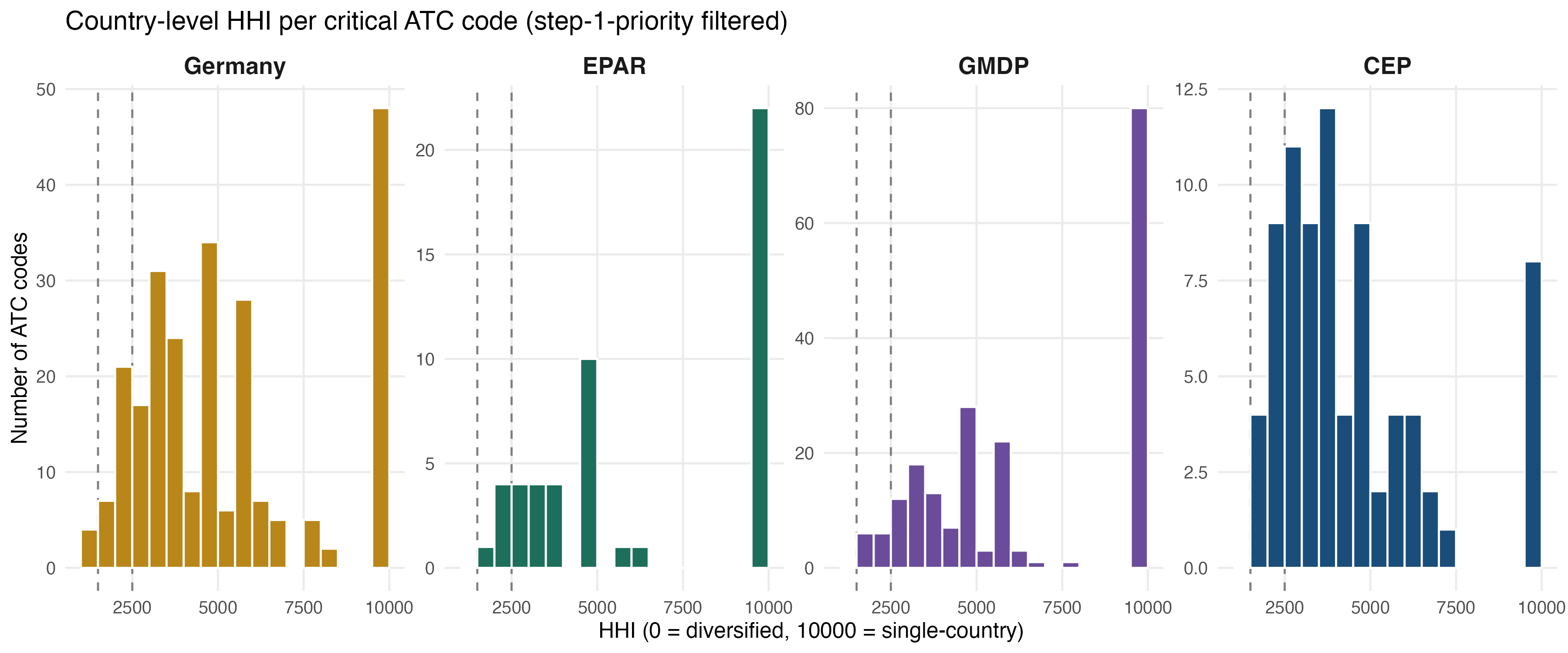}
  \caption{Distribution of country-level HHI per ATC code of the critical medicines (EU Union list), by source.
  Germany and EPAR use step-1 (active-substance) data where available, falling back to step-2 otherwise; EudraGMDP and CEP contain only step-1 manufacturers. Dashed lines mark the thresholds 1,500 / 2,500.}
  \label{fig:hhi_step1_priority_by_source}
\end{figure}

\begin{figure}[htbp]
  \centering
  \includegraphics[width=\textwidth]{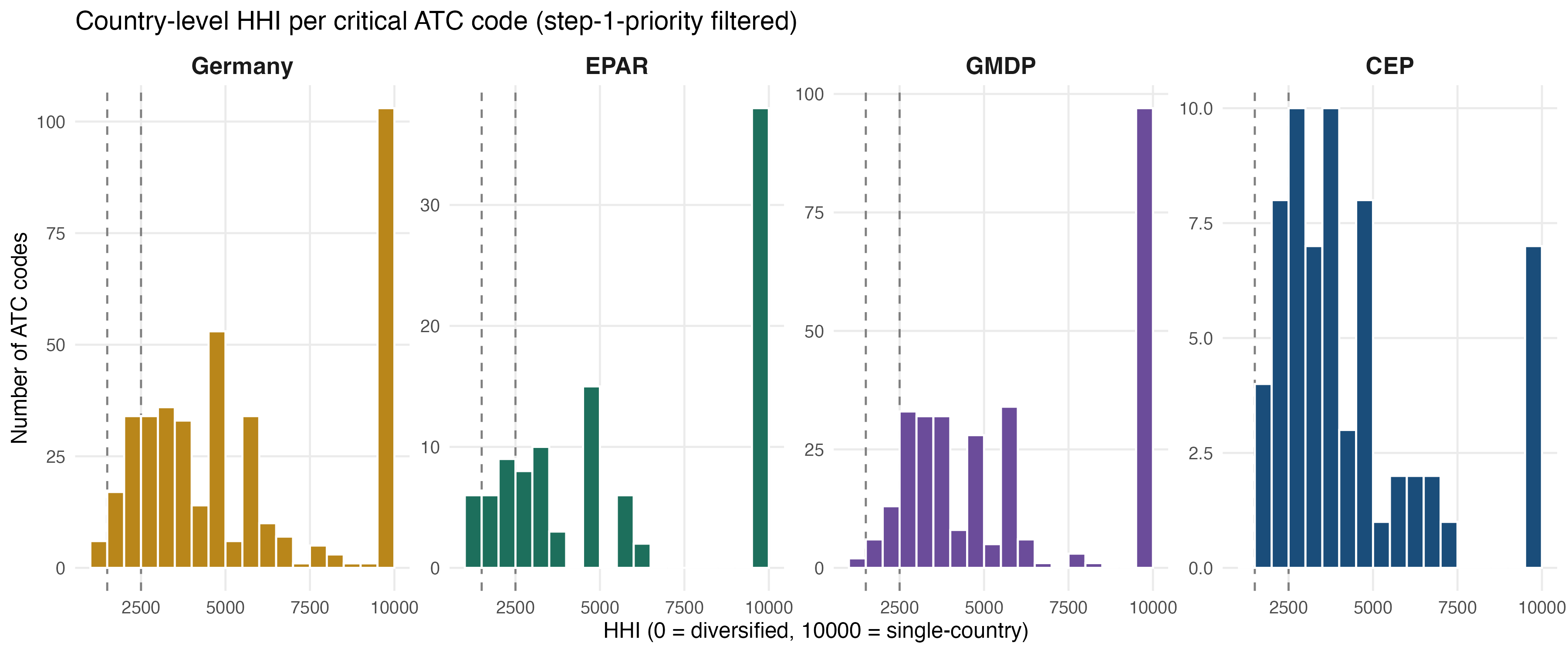}
  \caption{Distribution of country-level HHI per ATC code of the essential medicines (WHO EML), by source.
  Germany and EPAR use step-1 (active-substance) data where available, falling back to step-2 otherwise; EudraGMDP and CEP contain only step-1 manufacturers. Dashed lines mark the thresholds 1,500 / 2,500.}
  \label{fig:hhi_step1_priority_by_sourceWHO}
\end{figure}

\begin{figure}[htbp]
  \centering
  \includegraphics[width=0.95\textwidth]{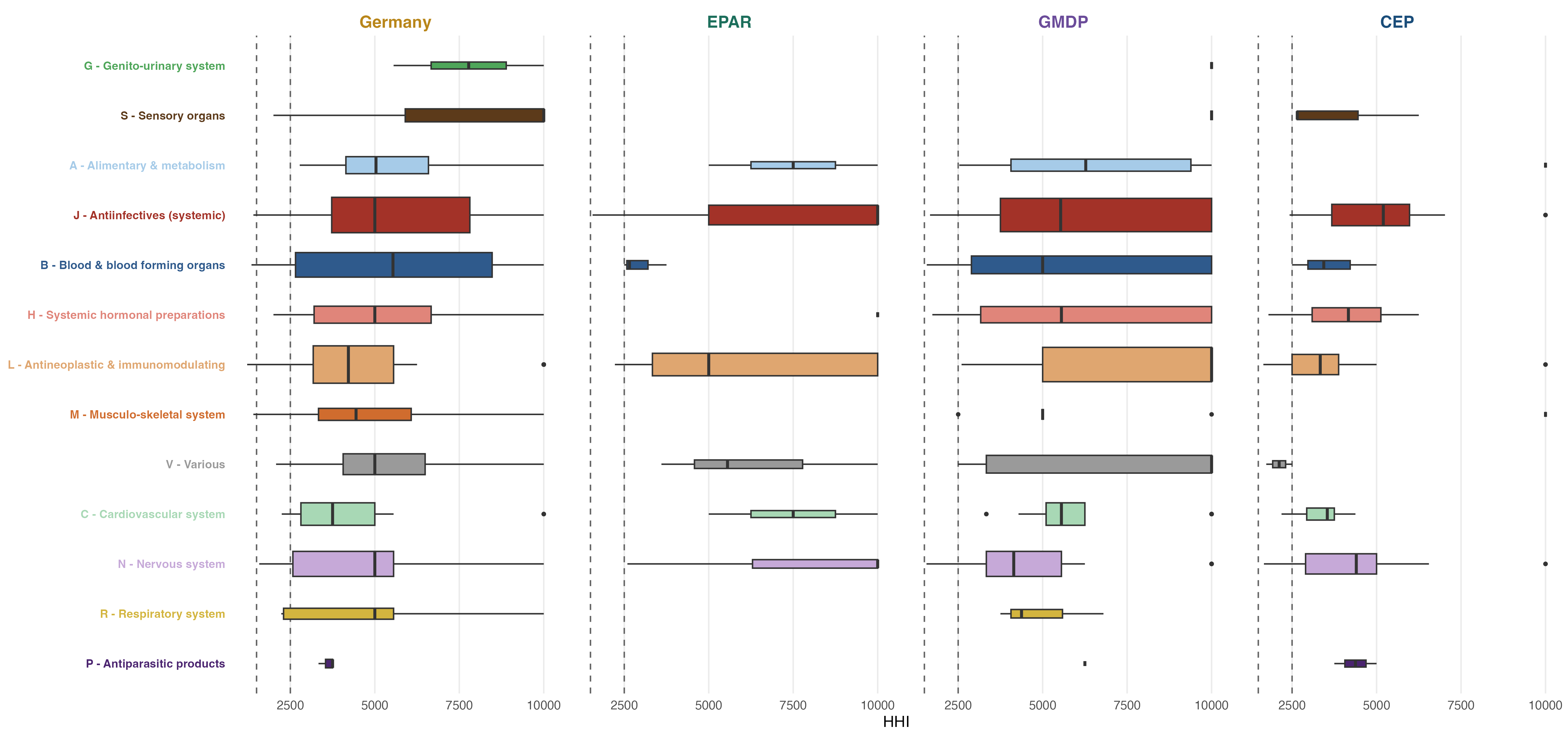}
  \caption{HHI from Figure~\ref{fig:hhi_step1_priority_by_source} (critical medicines), broken down by ATC Level 1 chapter. Box height reflects the number of ATC codes per chapter; chapters are ordered by median HHI across the four sources (Germany, EPAR, EudraGMDP, CEP).}
  \label{fig:hhi_by_chapter_by_source}
\end{figure}

\begin{figure}[htbp]
  \centering
  \includegraphics[width=0.95\textwidth]{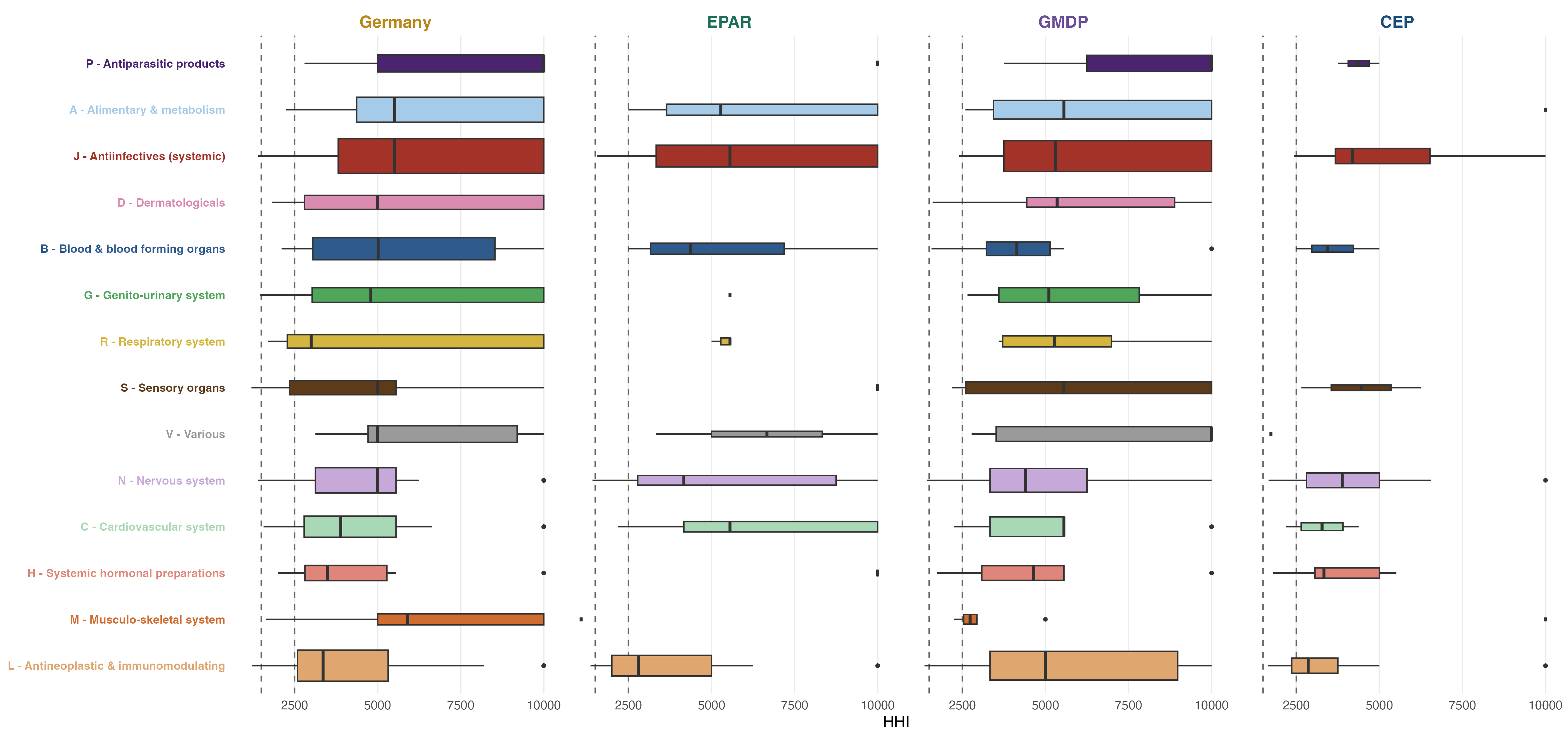}
  \caption{HHI from Figure~\ref{fig:hhi_step1_priority_by_sourceWHO} (essential medicines), broken down by ATC Level 1 chapter. Box height reflects the number of ATC codes per chapter; chapters are ordered by median HHI across the four sources (Germany, EPAR, EudraGMDP, CEP).}
  \label{fig:hhi_by_chapter_by_sourceWHO}
\end{figure}

For the country-level HHI (Methods, Eq.~\ref{eq:hhi}), Germany and EPAR use step-1 (API) data where available and step-2 data otherwise; EudraGMDP and CEP contain only step-1 manufacturers (for CEP, the certificate holders). Figures~\ref{fig:hhi_step1_priority_by_source} and~\ref{fig:hhi_step1_priority_by_sourceWHO} show the resulting distributions for the critical and essential medicines. For the critical medicines, 43\% of the EPAR codes, 40\% of the EudraGMDP codes and 19\% of the German codes originate from a single country (HHI = 10,000), compared with only 10\% of the CEP codes, consistent with CEP's broader, more international set of API producers. The essential medicines show the same ordering (EPAR 37\%, EudraGMDP 32\%, Germany 26\%, CEP 11\%). The sources also differ in how concentrated they show the same medicine to be (Table~\ref{tab:hhi_highest_by_source}): EudraGMDP gives the highest HHI among the four main sources for 68\% of the critical and 65\% of the essential medicines it covers, followed by EPAR (59\%) and Germany (51\%) for the critical and by Germany (61\%) and EPAR (52\%) for the essential medicines; CEP gives the highest HHI least often (30\% and 28\%). By ATC level-1 chapter (Figures~\ref{fig:hhi_by_chapter_by_source} and~\ref{fig:hhi_by_chapter_by_sourceWHO}), the German data show the highest concentration in small chapters: sensory organs (median HHI 10,000; 7 codes) and the genito-urinary system (median 7,778; 2 codes) for the critical medicines, and antiparasitic products (median 10,000; 19 codes) for the essential medicines. In contrast, anti-infectives for systemic use and antineoplastic and immunomodulating agents, the largest chapters by code count, span almost the full range of HHI values on both lists (from about 1,200--1,400 to 10,000), with medians of 5,000 and 4,218 for the critical and 5,510 and 3,358 for the essential medicines.

\begin{table}[!htbp]
\centering
\footnotesize 
\caption{Number of ATC codes for which each manufacturer data source gives the highest country-level Herfindahl--Hirschman index (HHI), for the critical medicines (EU Union list; 283 ATC codes with data from at least one source) and the essential medicines (WHO EML; 458 ATC codes). For each ATC code, the HHI was computed over the countries of its manufacturing sites in each source separately (step-1/API sites where available, otherwise step-2 sites; all sites for CEP), and the source with the highest HHI, i.e.\ the most concentrated picture of the supply, was counted. Ties are counted for every tied source (31 critical and 47 essential ATC codes). The share refers to the ATC codes covered by that source.
}
\label{tab:hhi_highest_by_source}
\setlength{\tabcolsep}{5pt}
\begin{tabular}{lrrrrrr}
\toprule
 & \multicolumn{3}{c}{Critical medicines (EU)} & \multicolumn{3}{c}{Essential medicines (WHO)} \\
\cmidrule(lr){2-4} \cmidrule(lr){5-7}
Data source & \shortstack[r]{Codes\\covered} & \shortstack[r]{Highest\\HHI} & \shortstack[r]{Share\\(\%)} & \shortstack[r]{Codes\\covered} & \shortstack[r]{Highest\\HHI} & \shortstack[r]{Share\\(\%)} \\
\midrule
Germany   & 247 & 126 & 51.0 & 398 & 241 & 60.6 \\
EPAR      &  51 &  30 & 58.8 & 103 &  53 & 51.5 \\
EudraGMDP & 200 & 136 & 68.0 & 301 & 196 & 65.1 \\
CEP       &  79 &  24 & 30.4 &  65 &  18 & 27.7 \\
\bottomrule
\end{tabular}
\end{table}

\begin{figure}[htbp]
  \centering
  \includegraphics[width=0.95\textwidth]{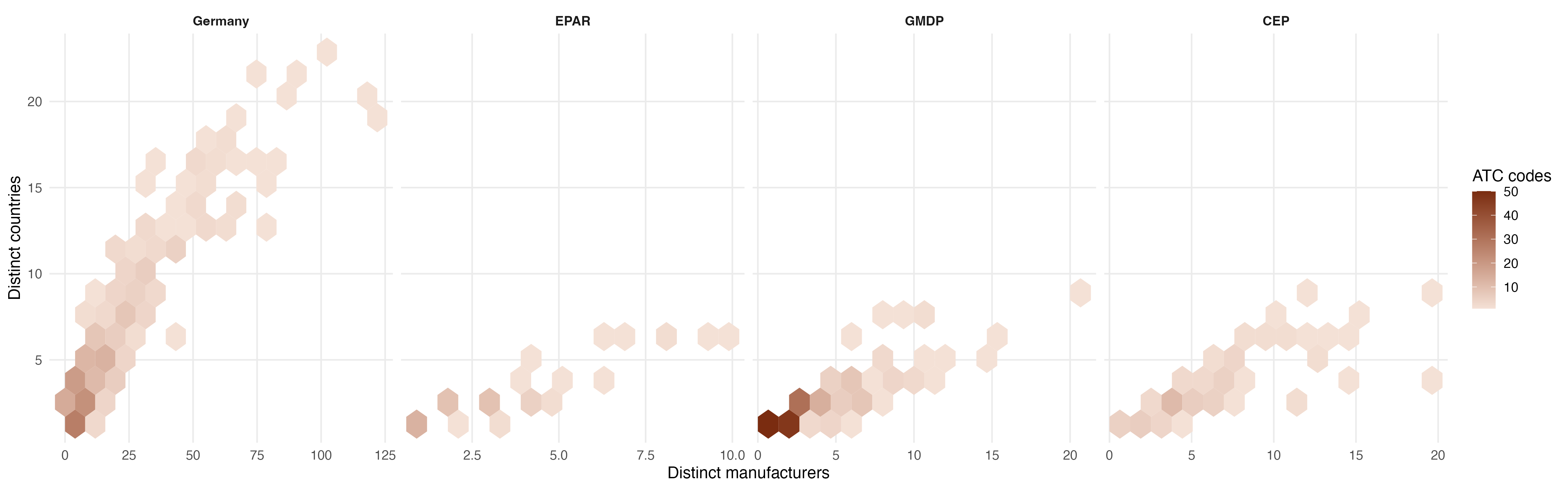}
  \caption{Number of distinct manufacturers and countries per ATC code of the critical medicines, by source (Germany, EPAR, EudraGMDP, CEP). Darker hexagonal bins indicate more ATC codes clustering at that manufacturer/country combination.}
  \label{fig:atc_summary_report}
\end{figure}

\begin{figure}[htbp]
  \centering
  \includegraphics[width=0.95\textwidth]{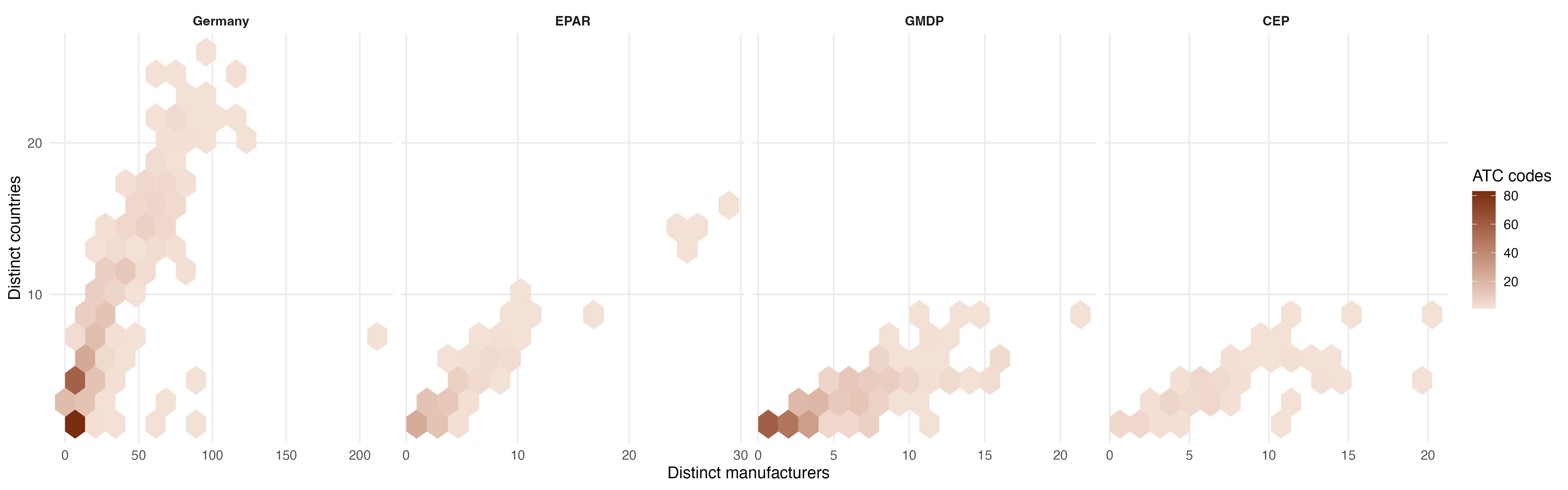}
  \caption{Number of distinct manufacturers and countries per ATC code of the essential medicines, by source (Germany, EPAR, EudraGMDP, CEP). Darker hexagonal bins indicate more ATC codes clustering at that manufacturer/country combination.}
  \label{fig:atc_summary_reportWHO}
\end{figure}

\begin{figure}[htbp]
  \centering
  \includegraphics[width=\textwidth]{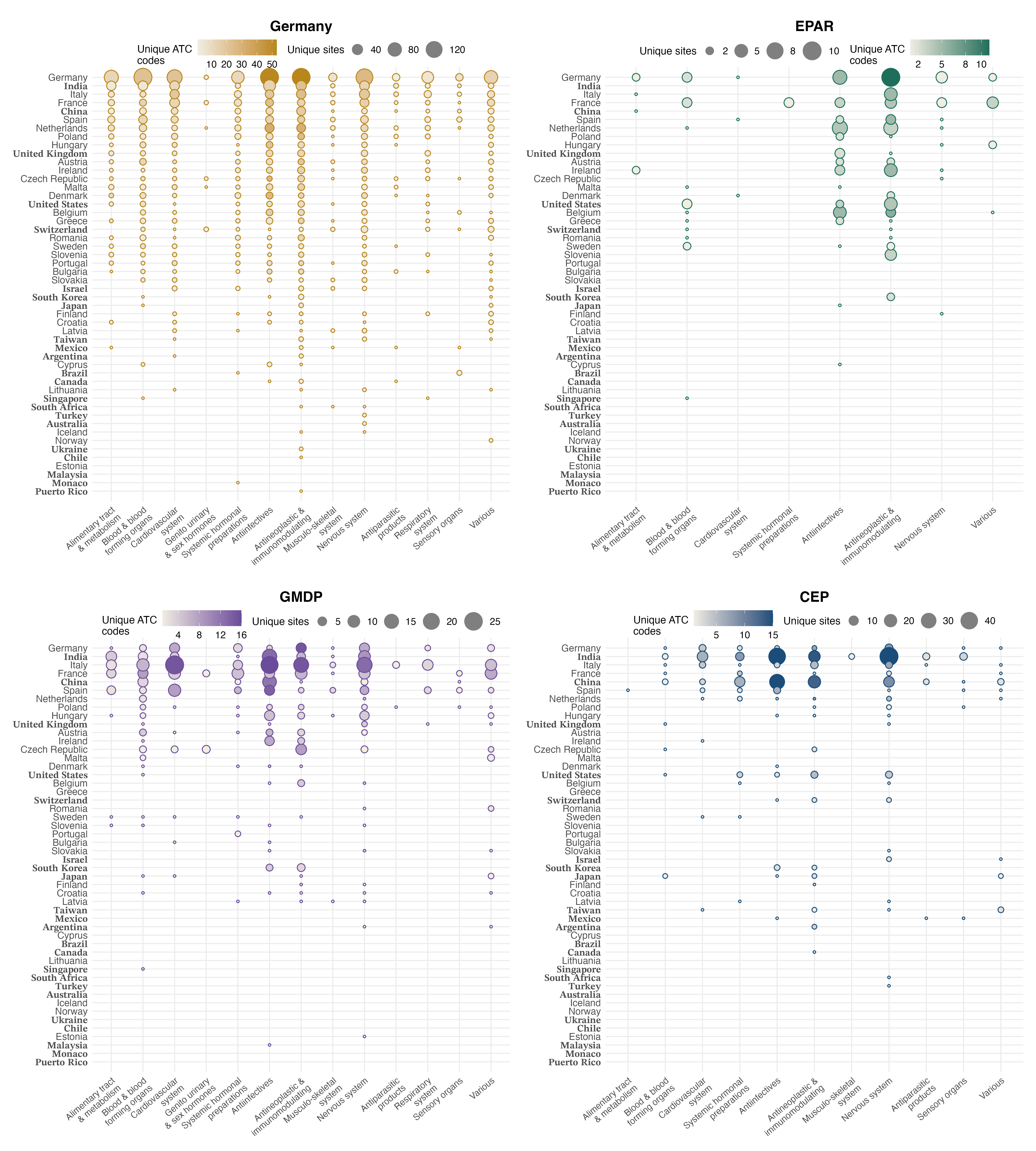}
  \caption{Manufacturing footprint by country and ATC therapeutic chapter for the critical medicines, for Germany, EPAR, EudraGMDP and CEP. Dot size indicates the number of unique manufacturing sites; dot color indicates the number of unique ATC codes covered. Non-EU/EEA countries are shown in bold. Each panel uses its own independent size/color scale.}
  \label{fig:bubble_matrix_by_source}
\end{figure}

\begin{figure}[htbp]
  \centering
  \includegraphics[width=\textwidth]{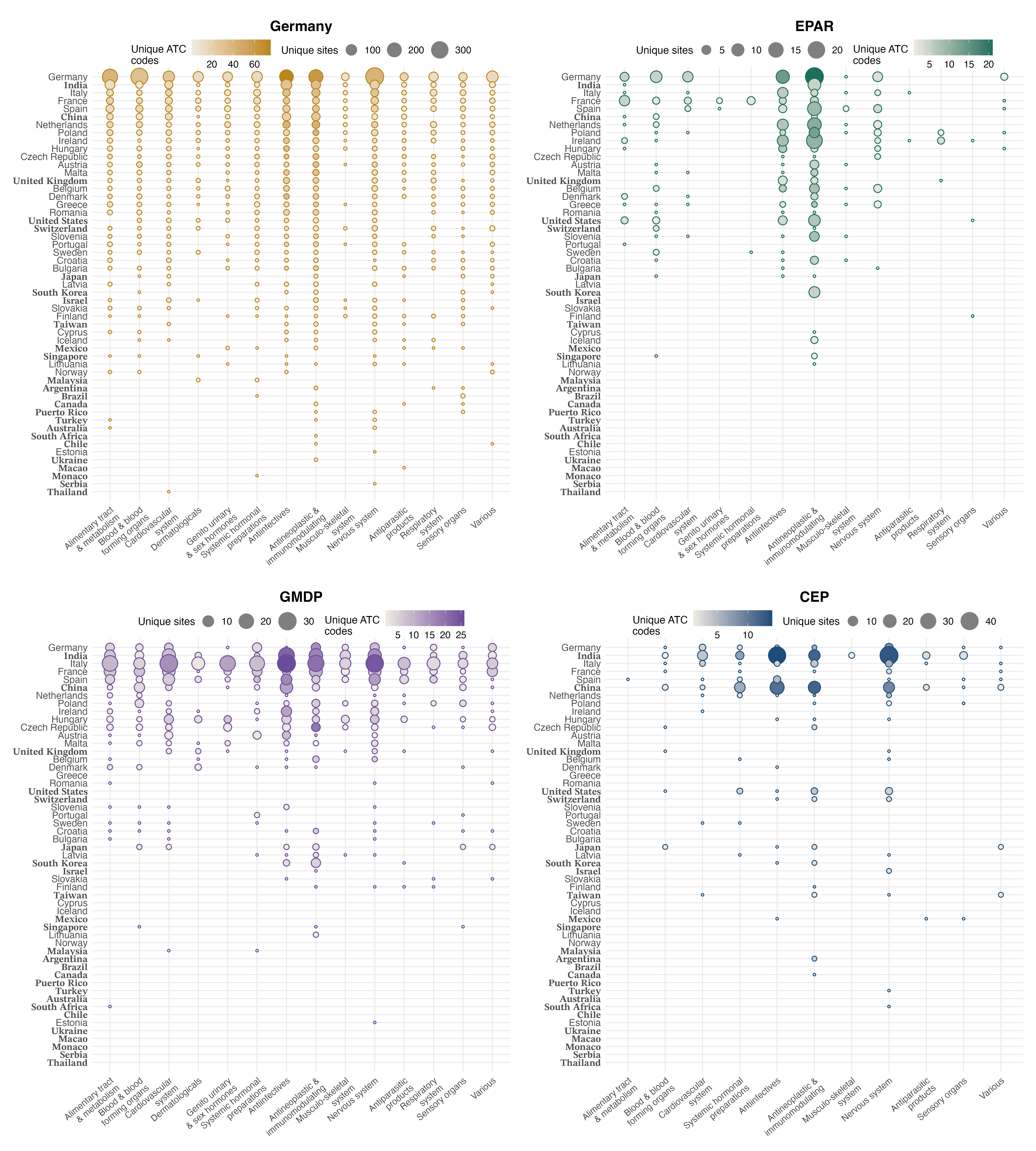}
  \caption{Manufacturing footprint by country and ATC therapeutic chapter for the essential medicines, for Germany, EPAR, EudraGMDP and CEP. Dot size indicates the number of unique manufacturing sites; dot color indicates the number of unique ATC codes covered. Non-EU/EEA countries are shown in bold. Each panel uses its own independent size/color scale.}
  \label{fig:bubble_matrix_by_sourceWHO}
\end{figure}

The numbers of manufacturers and countries per ATC code are closely related (Figures~\ref{fig:atc_summary_report} and~\ref{fig:atc_summary_reportWHO}; Spearman's $\rho = 0.84$ for critical medicines and $0.83$ for essential medicines in the German data). Across all sources, ATC codes cluster where both counts are low. Some codes have several manufacturers but only a few countries (6.5\% of the codes on either list have five or more sites in at most two countries), so more manufacturers do not necessarily lead to broader geographic coverage. Figures~\ref{fig:bubble_matrix_by_source} and~\ref{fig:bubble_matrix_by_sourceWHO} show the manufacturing footprint by ATC chapter and country. In almost every chapter, most manufacturing sites are located in India, China and a handful of European countries (Germany, France, Italy, Spain and the Netherlands). India and China appear in nearly all chapters; in absolute numbers, they contribute the most sites to anti-infectives and antineoplastic and immunomodulating agents, the two largest chapters.

By chapter (main-text Figure~\ref{fig:manufacturing_sites_by_chapter_country_group_source_combined}), India and China provide most non-EEA API sites in the German data for anti-infectives (86\% for the critical and 88\% for the essential medicines) and antineoplastic and immunomodulating agents (60\% and 65\%), but also, for example, for alimentary tract and metabolism (87\% and 92\%), the cardiovascular system (86\% and 76\%) and blood and blood-forming organs (75\% and 79\%). Anti-infectives and antineoplastic agents stand out by the absolute number of non-EEA API sites (86 and 114 for the critical, 173 and 190 for the essential medicines). Within each dataset, India and China account for similar shares of the sites across a range of chapters: in the German data, 14--19\% of the sites for antineoplastic and immunomodulating agents, anti-infectives, cardiovascular and alimentary tract medicines on the EU list (17--23\% on the WHO EML) and about 10\% for sensory organs, with India mostly contributing more sites than China.

API production is also more concentrated than batch release. In the German data, a medicine on the EU list has a median of 4 API sites but 13 batch-release sites (WHO EML: 5 and 14), and 76\% (WHO EML: 75\%) of medicines with both kinds of data have fewer API than batch-release sites. API sites also span fewer countries (median 3 versus 5), more often lie in a single country (22\% versus 14\%; WHO EML: 23\% versus 15\%) and have a higher median HHI (5,000 versus 3,814; WHO EML: 4,592 versus 3,750).

\subsection{Shortage models by manufacturer dataset}\label{si:shortage}

Table~\ref{tab:si_shortage_regional} reports the regional shortage model of the main text (Methods, Eq.~\ref{eq:logit_regional}) for each medicine list and manufacturer dataset: V1, Germany's register alone; V2, Germany and EPAR; V3, all four datasets, the model shown in the main text.

{\scriptsize
\setlength{\tabcolsep}{4pt}
\setlength{\LTcapwidth}{\textwidth}

\begin{longtable}{@{}llll@{}}
\caption{Regional shortage model for all medicine lists and manufacturer datasets. Logistic regression of shortage status (BfArM register; reports attributed to increased demand excluded) on the share of manufacturer entries per region (reference: EU/EEA), the breadth of the manufacturing base (number of countries, number of regions, log number of manufacturer entries), four ATC-chapter indicators and list membership, using all disclosed manufacturing sites. V1: Germany's national register; V2: Germany + EPAR authorisations; V3: Germany + EPAR authorisations + CEP certificate holders + EudraGMDP-certified API sites (main-text model). Shares per 10 percentage-point increase. Odds ratios with Wald 95\% confidence intervals (not adjusted for multiple testing). Statistical significance is assessed using a Bonferroni-adjusted (multiple testing) threshold for regional variables and using p-values for the other covariates at levels $^*$ ($<0.05$), $^**$ ($<0.01$), $^***$ ($<0.001$).}
\label{tab:si_shortage_regional} \\

\toprule
 & \shortstack[l]{V1:\\Germany} & \shortstack[l]{V2: Germany\\+ EPAR} & \shortstack[l]{V3: Germany + EPAR\\+ CEP + EudraGMDP} \\
\midrule
\multicolumn{4}{l}{\textbf{EU Union list of critical medicines}} \\
\quad \textit{Share of manufacturers in (per +10 pp):} & & & \\
\qquad China & $1.52\ (0.58\text{--}4.00)$ & $1.45\ (0.57\text{--}3.69)$ & $2.10\ (1.35\text{--}3.27)^{**}$ \\
\qquad India & $1.05\ (0.58\text{--}1.89)$ & $0.94\ (0.52\text{--}1.70)$ & $1.40\ (0.98\text{--}1.99)$ \\
\qquad Other Asia \& Oceania & $0.059\ (0.003\text{--}1.40)$ & $0.059\ (0.003\text{--}1.38)$ & $0.96\ (0.42\text{--}2.22)$ \\
\qquad North America & $0.32\ (0.032\text{--}3.16)$ & $0.27\ (0.029\text{--}2.47)$ & $1.17\ (0.50\text{--}2.72)$ \\
\qquad Non-EU Europe & $1.13\ (0.45\text{--}2.85)$ & $0.94\ (0.41\text{--}2.14)$ & $1.57\ (0.69\text{--}3.59)$ \\
\qquad Rest of world & n.e.$^{\dagger}$ & n.e.$^{\dagger}$ & $0.41\ (0.031\text{--}5.54)$ \\
\quad \textit{Breadth of manufacturing base:} & & & \\
\qquad N countries & $1.08\ (0.87\text{--}1.34)$ & $1.11\ (0.90\text{--}1.37)$ & $1.16\ (0.96\text{--}1.40)$ \\
\qquad N regions & $1.14\ (0.50\text{--}2.59)$ & $1.27\ (0.59\text{--}2.74)$ & $0.81\ (0.45\text{--}1.45)$ \\
\qquad log(1 + N entries) & $1.54\ (0.51\text{--}4.70)$ & $1.07\ (0.36\text{--}3.16)$ & $0.92\ (0.34\text{--}2.47)$ \\
\quad \textit{ATC chapter (ref.\ all other chapters):} & & & \\
\qquad Anti-infectives (J) & $0.086\ (0.010\text{--}0.74)^{*}$ & $0.19\ (0.038\text{--}0.98)^{*}$ & $0.35\ (0.11\text{--}1.16)$ \\
\qquad Antineoplastic \& immunomod.\ (L) & $2.10\ (0.75\text{--}5.89)$ & $1.85\ (0.68\text{--}5.03)$ & $1.30\ (0.50\text{--}3.41)$ \\
\qquad Alimentary tract \& metabolism (A) & $1.40\ (0.23\text{--}8.54)$ & $1.37\ (0.23\text{--}8.05)$ & $1.88\ (0.33\text{--}10.65)$ \\
\qquad Cardiovascular (C) & $1.01\ (0.23\text{--}4.49)$ & $1.00\ (0.23\text{--}4.39)$ & $1.10\ (0.27\text{--}4.50)$ \\
\quad On WHO EML & $1.82\ (0.68\text{--}4.91)$ & $1.67\ (0.65\text{--}4.25)$ & $1.21\ (0.51\text{--}2.91)$ \\
\quad \textit{Codes (shortages)} & 247 (29) & 255 (30) & 283 (36) \\
\quad \textit{AUC / McFadden $R^2$} & 0.82 / 0.21 & 0.80 / 0.18 & 0.76 / 0.13 \\
\quad \textit{Shortages per predictor} & 2.1 & 2.1 & 2.6 \\
\addlinespace
\multicolumn{4}{l}{\textbf{WHO Model List of Essential Medicines}} \\
\quad \textit{Share of manufacturers in (per +10 pp):} & & & \\
\qquad China & $1.37\ (0.83\text{--}2.28)$ & $1.36\ (0.81\text{--}2.26)$ & $1.59\ (1.13\text{--}2.26)$ \\
\qquad India & $1.25\ (0.84\text{--}1.87)$ & $1.20\ (0.80\text{--}1.82)$ & $1.34\ (0.99\text{--}1.83)$ \\
\qquad Other Asia \& Oceania & $1.37\ (0.58\text{--}3.22)$ & $1.28\ (0.54\text{--}3.03)$ & $1.42\ (0.81\text{--}2.47)$ \\
\qquad North America & $1.37\ (0.55\text{--}3.38)$ & $1.04\ (0.43\text{--}2.56)$ & $1.17\ (0.49\text{--}2.78)$ \\
\qquad Non-EU Europe & $2.01\ (1.19\text{--}3.40)$ & $1.77\ (0.98\text{--}3.22)$ & $1.84\ (0.95\text{--}3.58)$ \\
\qquad Rest of world & $1.04\ (0.37\text{--}2.94)$ & $1.00\ (0.34\text{--}2.94)$ & $1.11\ (0.40\text{--}3.11)$ \\
\quad \textit{Breadth of manufacturing base:} & & & \\
\qquad N countries & $1.17\ (1.03\text{--}1.33)^{*}$ & $1.15\ (1.02\text{--}1.30)^{*}$ & $1.12\ (1.00\text{--}1.26)$ \\
\qquad N regions & $0.57\ (0.35\text{--}0.91)^{*}$ & $0.62\ (0.39\text{--}1.00)$ & $0.64\ (0.42\text{--}0.98)^{*}$ \\
\qquad log(1 + N entries) & $1.26\ (0.70\text{--}2.27)$ & $1.31\ (0.73\text{--}2.37)$ & $1.47\ (0.82\text{--}2.62)$ \\
\quad \textit{ATC chapter (ref.\ all other chapters):} & & & \\
\qquad Anti-infectives (J) & $0.21\ (0.068\text{--}0.68)^{**}$ & $0.22\ (0.069\text{--}0.68)^{**}$ & $0.35\ (0.14\text{--}0.87)^{*}$ \\
\qquad Antineoplastic \& immunomod.\ (L) & $0.91\ (0.40\text{--}2.09)$ & $0.90\ (0.39\text{--}2.10)$ & $0.92\ (0.40\text{--}2.11)$ \\
\qquad Alimentary tract \& metabolism (A) & $0.64\ (0.20\text{--}2.08)$ & $0.65\ (0.20\text{--}2.10)$ & $0.69\ (0.21\text{--}2.21)$ \\
\qquad Cardiovascular (C) & $0.60\ (0.16\text{--}2.27)$ & $0.57\ (0.15\text{--}2.15)$ & $0.50\ (0.14\text{--}1.83)$ \\
\quad On EU Union list & $1.50\ (0.78\text{--}2.89)$ & $1.54\ (0.80\text{--}2.94)$ & $1.55\ (0.83\text{--}2.91)$ \\
\quad \textit{Codes (shortages)} & 398 (51) & 402 (51) & 458 (56) \\
\quad \textit{AUC / McFadden $R^2$} & 0.75 / 0.12 & 0.73 / 0.11 & 0.73 / 0.11 \\
\quad \textit{Shortages per predictor} & 3.6 & 3.6 & 4.0 \\
\addlinespace
\multicolumn{4}{l}{\textbf{On both lists (EU $\cap$ WHO)}} \\
\quad \textit{Share of manufacturers in (per +10 pp):} & & & \\
\qquad China & $1.39\ (0.42\text{--}4.60)$ & $1.39\ (0.43\text{--}4.51)$ & $1.89\ (1.16\text{--}3.08)$ \\
\qquad India & $1.11\ (0.57\text{--}2.18)$ & $1.06\ (0.54\text{--}2.08)$ & $1.34\ (0.91\text{--}1.97)$ \\
\qquad Other Asia \& Oceania & n.e.$^{\dagger}$ & n.e.$^{\dagger}$ & $0.94\ (0.34\text{--}2.62)$ \\
\qquad North America & $0.39\ (0.021\text{--}7.04)$ & $0.37\ (0.026\text{--}5.15)$ & $0.65\ (0.11\text{--}3.84)$ \\
\qquad Non-EU Europe & $0.58\ (0.10\text{--}3.27)$ & $0.54\ (0.097\text{--}3.04)$ & $1.19\ (0.24\text{--}5.80)$ \\
\qquad Rest of world & n.e.$^{\dagger}$ & n.e.$^{\dagger}$ & $0.69\ (0.086\text{--}5.55)$ \\
\quad \textit{Breadth of manufacturing base:} & & & \\
\qquad N countries & $1.11\ (0.85\text{--}1.46)$ & $1.11\ (0.83\text{--}1.47)$ & $1.15\ (0.92\text{--}1.45)$ \\
\qquad N regions & $0.99\ (0.37\text{--}2.65)$ & $1.10\ (0.43\text{--}2.80)$ & $0.70\ (0.37\text{--}1.34)$ \\
\qquad log(1 + N entries) & $1.66\ (0.41\text{--}6.73)$ & $1.59\ (0.37\text{--}6.76)$ & $1.03\ (0.30\text{--}3.49)$ \\
\quad \textit{ATC chapter (ref.\ all other chapters):} & & & \\
\qquad Anti-infectives (J) & $0.074\ (0.008\text{--}0.69)^{*}$ & $0.074\ (0.008\text{--}0.70)^{*}$ & $0.31\ (0.079\text{--}1.20)$ \\
\qquad Antineoplastic \& immunomod.\ (L) & $1.65\ (0.46\text{--}5.94)$ & $1.62\ (0.44\text{--}5.90)$ & $1.25\ (0.38\text{--}4.06)$ \\
\qquad Alimentary tract \& metabolism (A) & $0.75\ (0.068\text{--}8.37)$ & $0.67\ (0.060\text{--}7.46)$ & $1.47\ (0.14\text{--}15.19)$ \\
\qquad Cardiovascular (C) & $0.86\ (0.13\text{--}5.87)$ & $0.85\ (0.12\text{--}5.81)$ & $0.95\ (0.17\text{--}5.39)$ \\
\quad \textit{Codes (shortages)} & 155 (22) & 156 (22) & 179 (26) \\
\quad \textit{AUC / McFadden $R^2$} & 0.86 / 0.25 & 0.86 / 0.26 & 0.74 / 0.11 \\
\quad \textit{Shortages per predictor} & 1.7 & 1.7 & 2.0 \\
\bottomrule
\multicolumn{4}{@{}p{0.95\linewidth}@{}}{%
\footnotesize
Regional shares: $^{*}q<0.05$, $^{**}q<0.01$, $^{***}q<0.001$. Other covariates: $^{*}p<0.05$, $^{**}p<0.01$, $^{***}p<0.001$ (unadjusted). Reference region: EU/EEA. Rest of world: Latin America and Africa. $^{\dagger}$n.e.: not estimable (quasi-complete separation).
} \\

\end{longtable}
}

\subsection{Trade}\label{si:trade}

\begin{figure}[H]
  \centering
  \includegraphics[width=\textwidth]{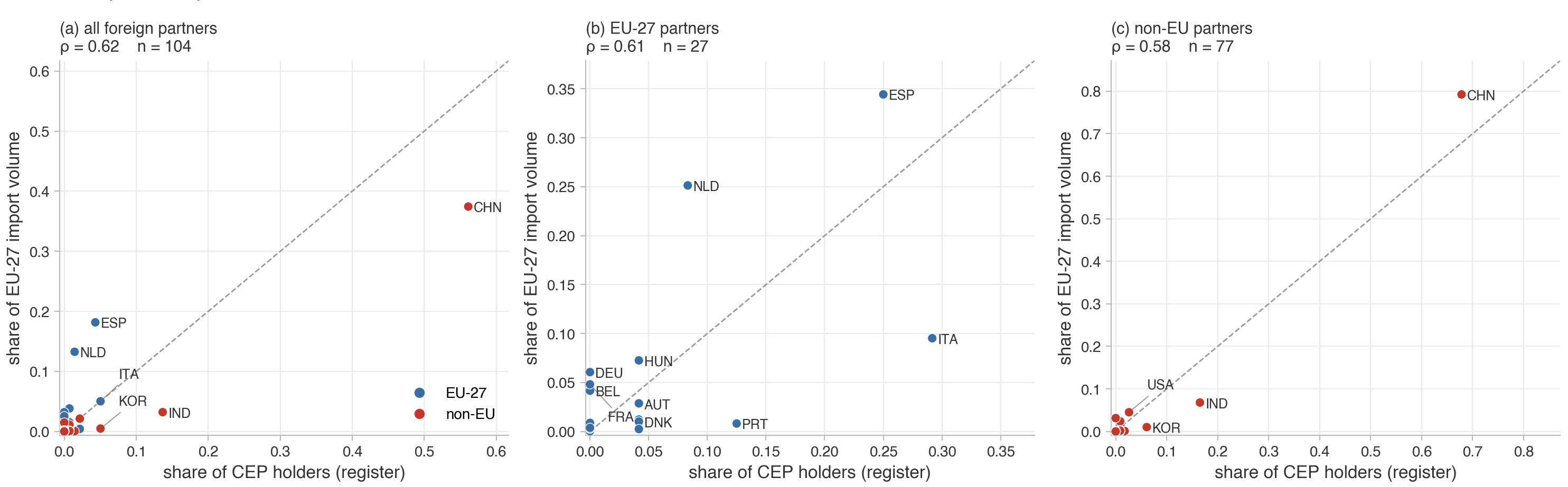}
  \caption{Correlation between regulatory capacity and physical trade. Each panel compares a country's share of CEP holders with its share of EU-27 antibiotic import volume, for (a) all partners, (b) EU-27 partners and (c) non-EU partners. Shares are computed within each partner group, and the dashed line marks equal shares. Spearman $\rho = 0.58$--$0.62$ and $D = 0.19$--$0.47$ across the three groups.}
  \label{fig:cep_trade_scatter}
\end{figure}

\paragraph{Regulatory capacity and trade.} Physical trade flows are broadly consistent with the CEP register, whose certificate holders are predominantly located outside the EEA. We find a rank correlation between a country's share of CEP holders and its share of EU-27 antibiotic import volume, for all partners (Spearman $\rho = 0.62$, $D = 0.41$), EU-27 partners ($\rho = 0.61$, $D = 0.47$) and non-EU partners ($\rho = 0.58$, $D = 0.19$; Figure~\ref{fig:cep_trade_scatter}),where $D$ (Methods) is the share of the total that would have to move between countries for the two distributions to match. The mismatch comes from a few countries: among all partners, China holds 56\% of CEP holders but supplies 37\% of import volume, whereas Spain (4\% against 18\%) and the Netherlands (1\% against 13\%) supply far more than their share of CEP holders; within the EU-27, Italy holds 29\% of CEP holders but supplies 10\% of volume, and the Netherlands 8\% against 25\%. Among non-EU partners, the 11 countries with CEP holders supply 96\% of the EU-27's antibiotic import volume from outside the EU, and the remaining 66 supply 4\% (Table~\ref{tab:cep_split}). China alone accounts for 68\% of non-EU CEP holders and 79\% of that volume.

\begin{table}[ht]
\centering
\caption{Non-EU partner countries of the EU-27 with at least one valid CEP holder for antibiotics (HS 294110, 294130, 294150 and 294190 pooled): number of CEP holders, share of all non-EU CEP holders, and share of EU-27 antibiotic import volume from non-EU partners (BACI 2024). The last row pools the 66 non-EU exporters without a CEP holder; the largest of them is SGP (3.1\%). }
\label{tab:cep_split}
\footnotesize
\setlength{\tabcolsep}{4pt}         
\renewcommand{\arraystretch}{0.9}   
\begin{tabular}{lrrr}
\toprule
Country & CEP holders & Share of CEP holders & Share of import volume \\
\midrule
CHN & 78 & 67.8\% & 79.2\% \\
IND & 19 & 16.5\% & 6.8\% \\
KOR & 7 & 6.1\% & 1.0\% \\
USA & 3 & 2.6\% & 4.5\% \\
MAC & 2 & 1.7\% & 0.1\% \\
CHE & 1 & 0.9\% & 2.4\% \\
GBR & 1 & 0.9\% & 1.5\% \\
JPN & 1 & 0.9\% & 0.3\% \\
BRA & 1 & 0.9\% & 0.2\% \\
MEX & 1 & 0.9\% & 0.1\% \\
TUR & 1 & 0.9\% & 0.1\% \\
\midrule
With CEP holders (11 countries) & 115 & 100.0\% & 96.3\% \\
Without CEP holders (66 countries) & 0 & 0.0\% & 3.7\% \\
\bottomrule
\end{tabular}
\end{table}

\begin{figure}[H]
  \centering
  \makebox[\textwidth][c]{%
    \subfloat[]{%
      \includegraphics[width=0.45\textwidth]{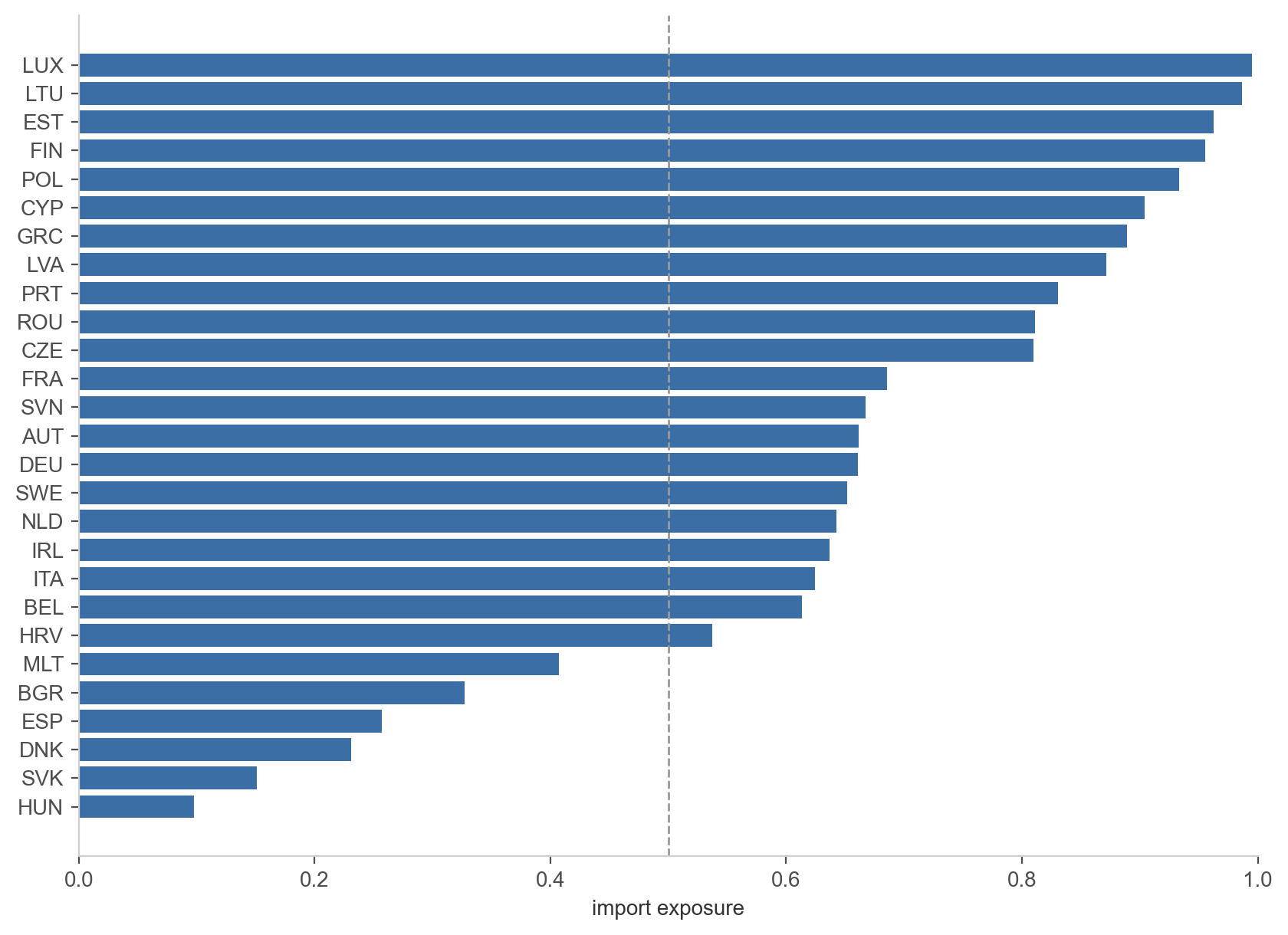}%
      \label{fig:exposure}%
    }%
    \hspace{0.03\textwidth}
    \subfloat[]{%
      \includegraphics[width=0.45\textwidth]{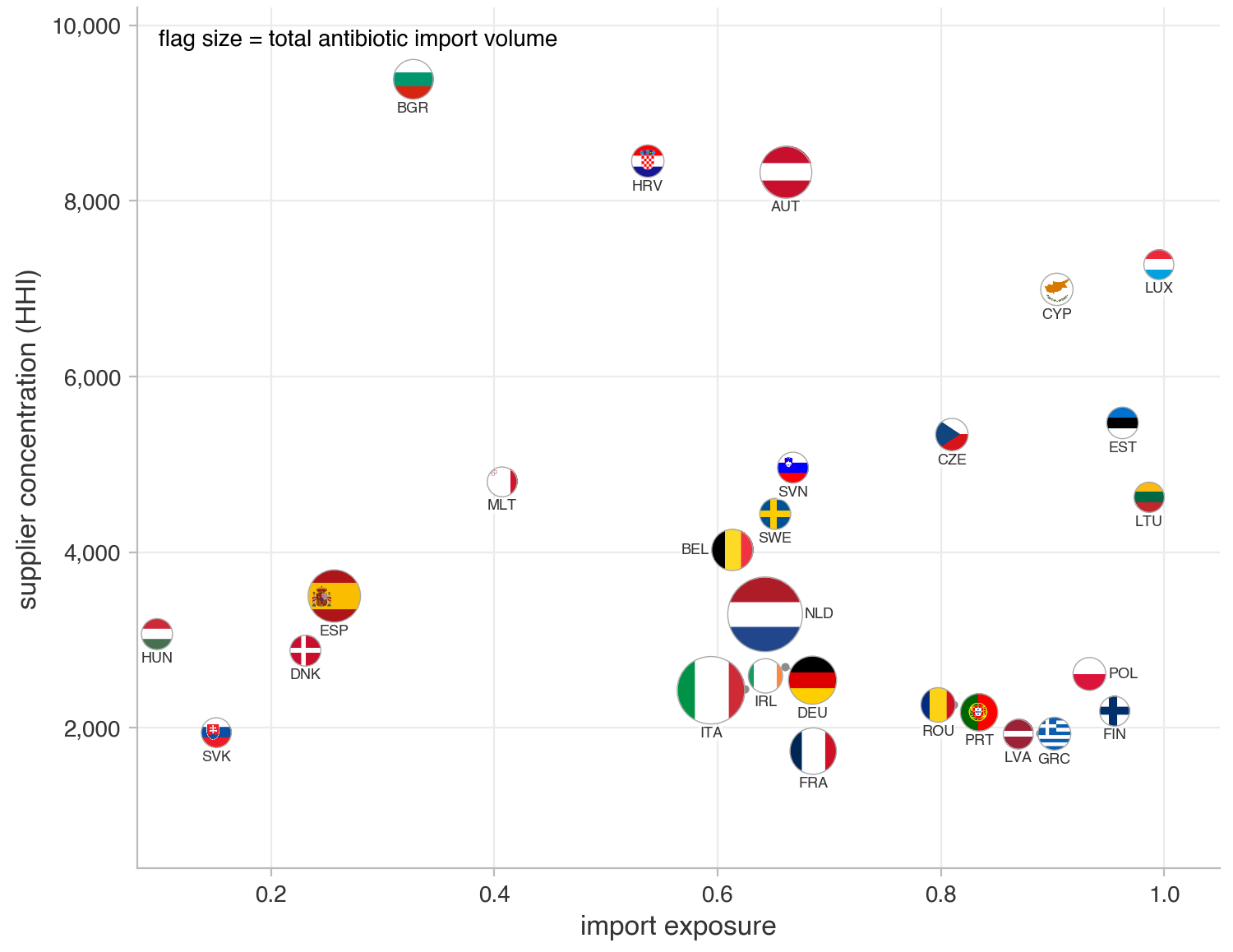}%
      \label{fig:fragility}%
    }%
  }
\caption{Structural vulnerabilities in EU-27 antibiotic sourcing by volume. \textbf{(a)} Import exposure by member state, defined as the share of total antibiotic trade consisting of imports (0 = exports only, 1 = imports only; values below 0.5 indicate net exporters); the EU-27 mean is 0.66. \textbf{(b)} Import exposure against supplier concentration (Herfindahl-Hirschman Index of import shares, 0--10,000); size is proportional to total antibiotic import volume. The upper-right quadrant (import exposure above 0.5 and HHI above 5,000) contains net importers with a concentrated supplier base.}
  \label{fig:exposure_fragility}
\end{figure}

\paragraph{Import exposure and supplier concentration.} Import exposure, the share of imports in a country's total antibiotic trade (sum of imports and exports), averages 0.66 by volume and 0.61 by value across the EU-27 and exceeds 0.5 in 21 of the 27 member states (Figure~\ref{fig:exposure}). These findings confirm that most EU member states have a negative trade balance in antibiotics. Figure~\ref{fig:fragility} further relates each member state's import exposure to its supplier concentration, measured by the HHI of its import shares. An HHI above 5,000 corresponds to fewer than two equally sized suppliers. Six of the 21 net-importing member states exceed this threshold and lie in the upper-right quadrant.

\begin{figure}[H]
  \centering
  \includegraphics[width=0.75\textwidth]{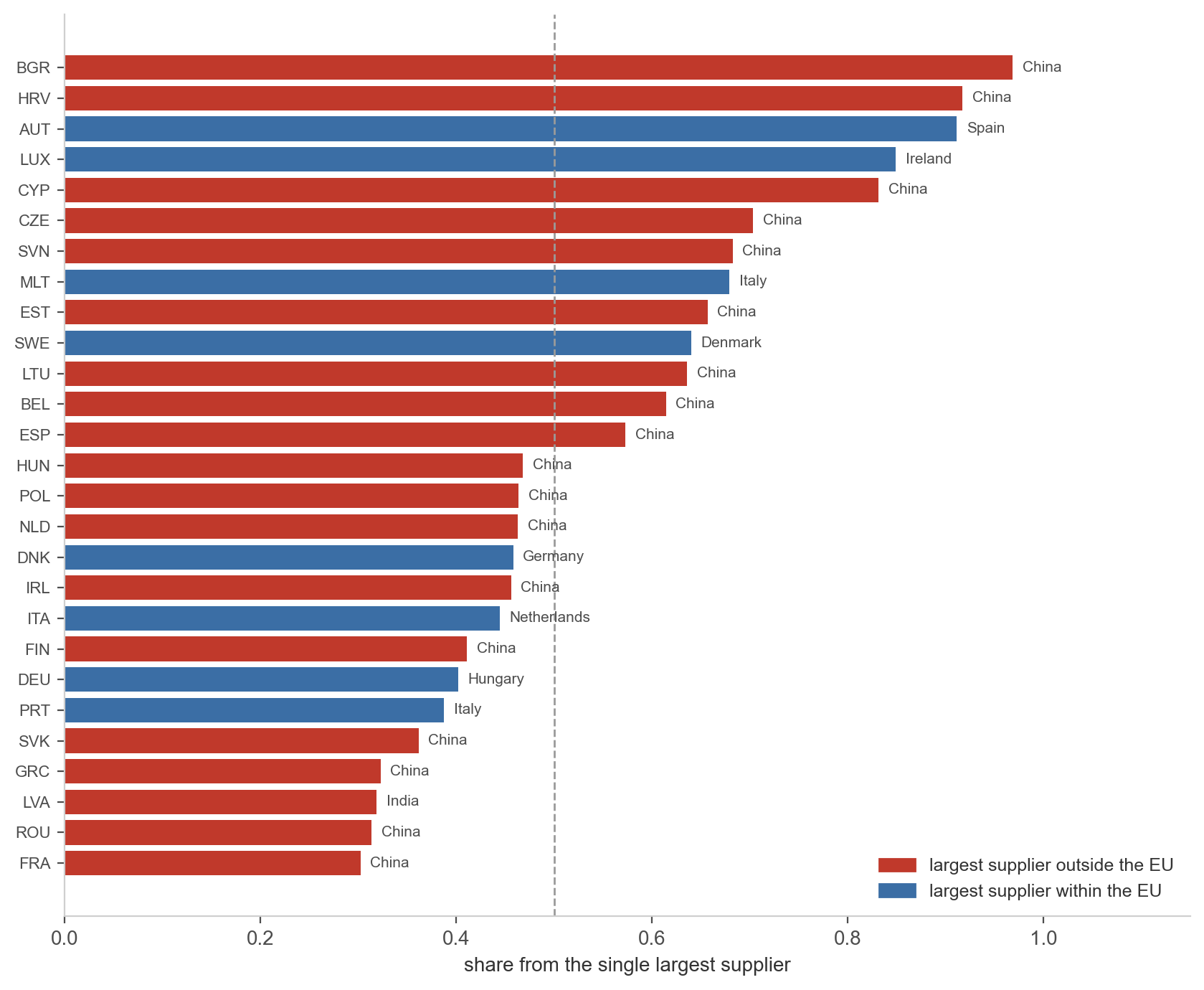}
  \caption{Single-sourcing of antibiotic imports in the EU-27, by import volume. For each country the
  bar gives the share coming from its single largest supplier, which is named at the end of the bar and
  coloured red when it is outside the EU; the dashed line marks the 50\% single-sourcing threshold.
  Thirteen of the 27 countries lie above it.}
  \label{fig:single}
\end{figure}

\begin{figure}[H]
  \centering
  \includegraphics[width=0.75\textwidth]{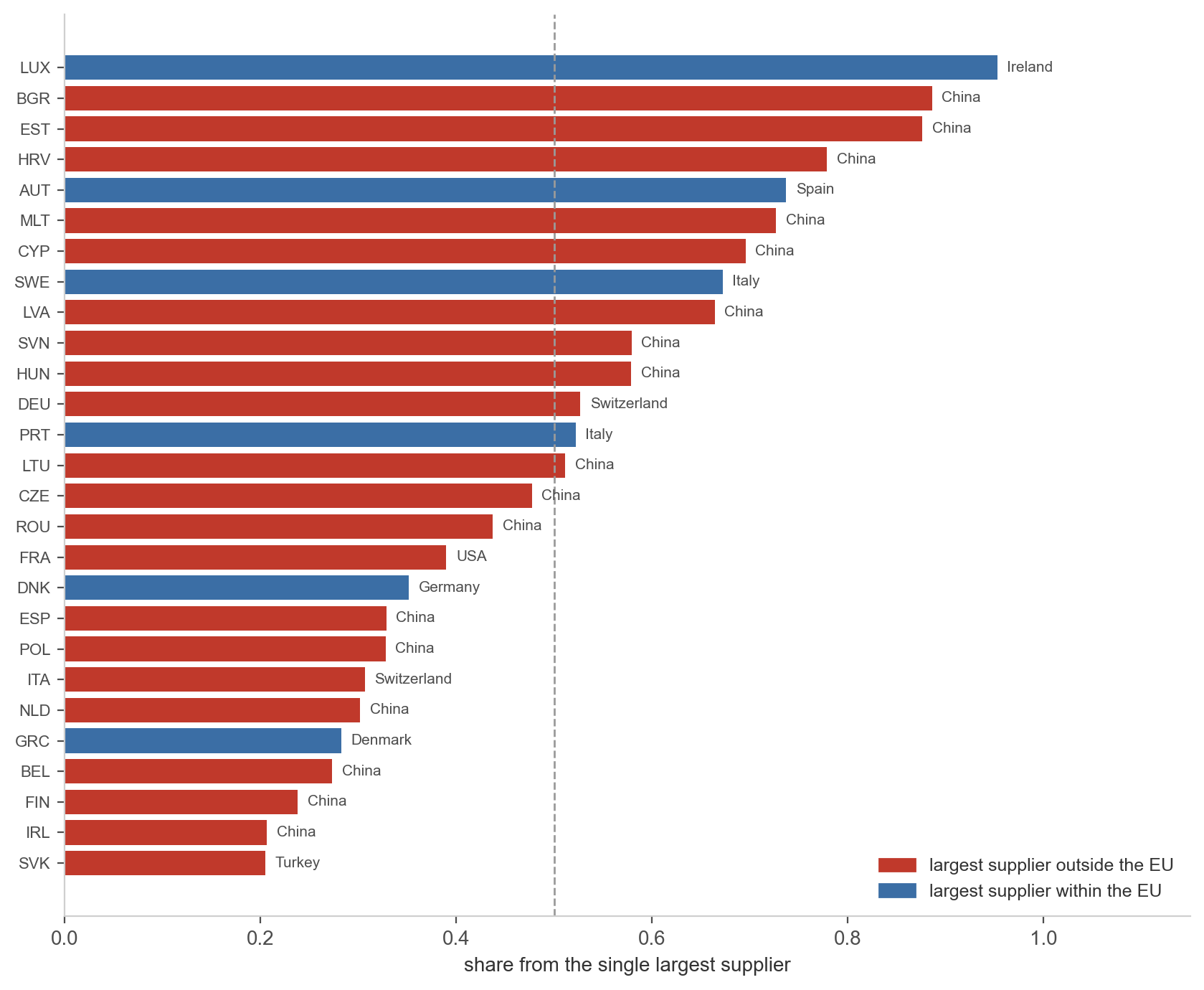}
  \caption{Single-sourcing of antibiotic imports in the EU-27, by import value, the value counterpart
  of Figure~\ref{fig:single}. Fourteen of the 27 countries draw more than half of their import value
  from a single supplier.}
  \label{fig:single_val}
\end{figure}

\paragraph{Single-sourcing.}
Figures~\ref{fig:single} and~\ref{fig:single_val} report, for each EU-27 country, the share of its
antibiotic imports that comes from its single largest supplier, with the supplier named and coloured
red when it lies outside the EU. Thirteen of the 27 countries are single-sourced by volume (more than
half of imports from one country) and fourteen by value; in most single-sourced cases the dominant
supplier is extra-EU, and most often it is China. This is the country-level detail behind the
concentration axis of the fragility map (Figure~\ref{fig:fragility}).

\begin{figure}[H]
  \centering
  \includegraphics[width=0.8\textwidth]{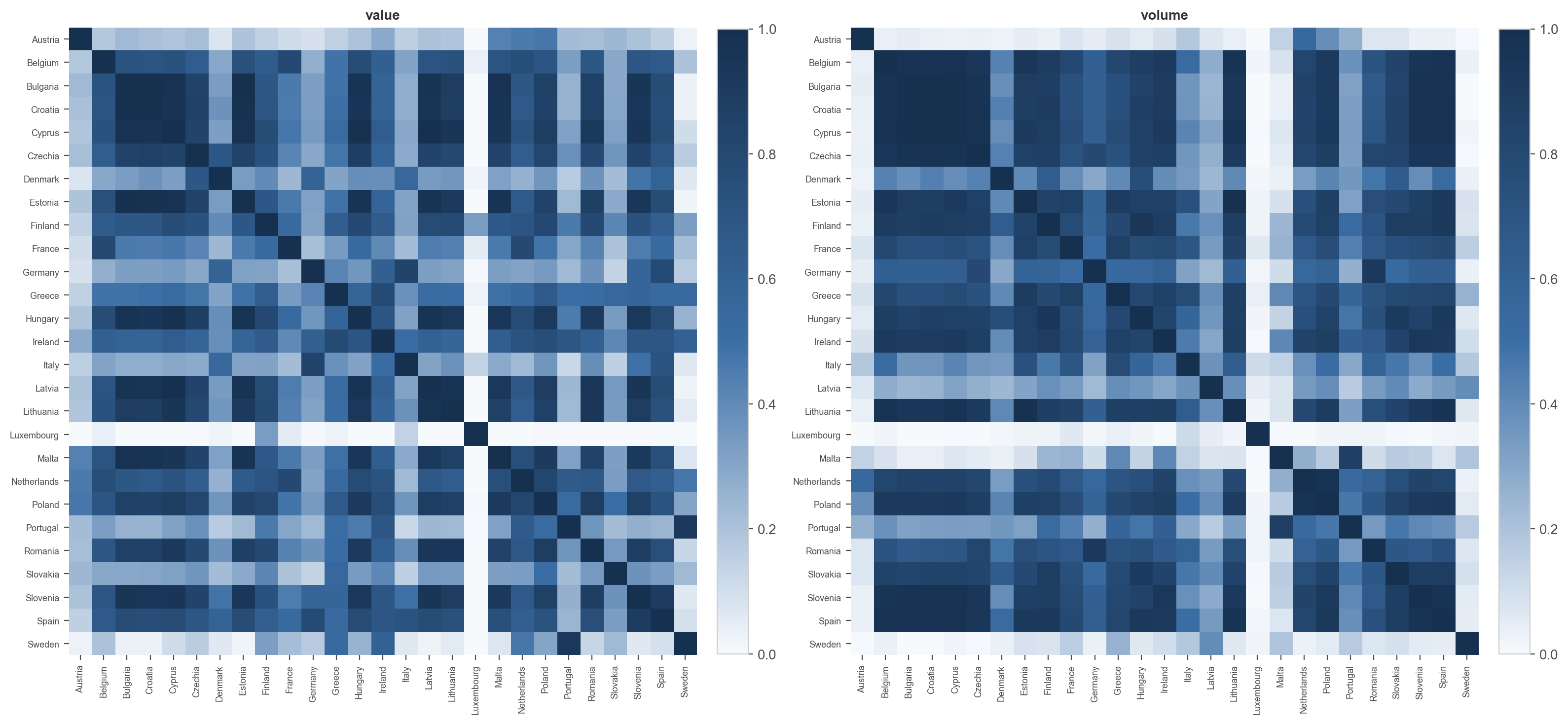}
  \caption{ Similarity of national antibiotic sourcing across the EU-27. Each panel is a
  country-by-country matrix whose entry is the cosine similarity between the import-share profiles of
  two member states, computed from bilateral trade pooled over the four antibiotic customs lines. A
  value of 1 means the two countries import from an identical mix of suppliers and 0 means their
  suppliers do not overlap; each cell compares two sourcing profiles and is not itself a trade flow.
  Panel (a) uses import value, panel (b) import volume. The mean over all country pairs is 0.50 by
  value and 0.52 by volume, indicating a shared, and therefore commonly exposed, supplier base.}
  \label{fig:cosine}
\end{figure}

\begin{figure}[H]
  \centering
  \includegraphics[width=\textwidth]{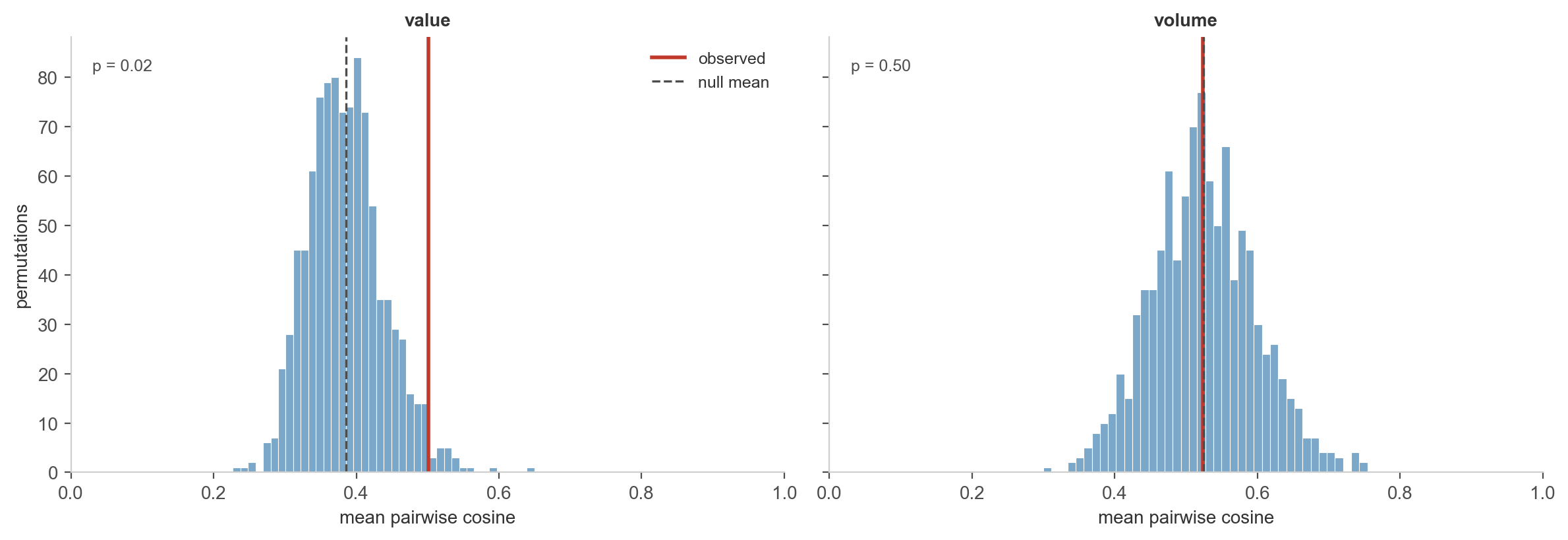}
  \caption{Marginal-preserving null for EU-27 sourcing similarity, by import value (left) and volume
  (right). The histogram is the mean pairwise cosine under $1{,}000$ permutations that keep each
  importer's concentration profile and each supplier's global export weight fixed; the red line is the
  observed value and the dashed line the null mean.}
  \label{fig:cosinenull}
\end{figure}

\paragraph{Sourcing-similarity null test.}
To test genuine co-location, we compare the observed EU-27 mean
cosine (Figure~\ref{fig:cosine}) to a null in which each importer keeps its own concentration profile and each supplier keeps its
global export weight, but the specific suppliers a country draws are reshuffled at random (Methods).
Figure~\ref{fig:cosinenull} shows the resulting null distribution with the observed value marked. By
value the observed similarity lies clearly above the null ($p\approx0.02$), so EU countries concentrate
on the same suppliers more than supplier sizes alone would force; by volume it is indistinguishable
from the null ($p\approx0.50$), meaning the tonnage similarity is fully explained by everyone relying
on the same large producers.

\begin{figure}[H]
  \centering
  \includegraphics[width=0.7\textwidth]{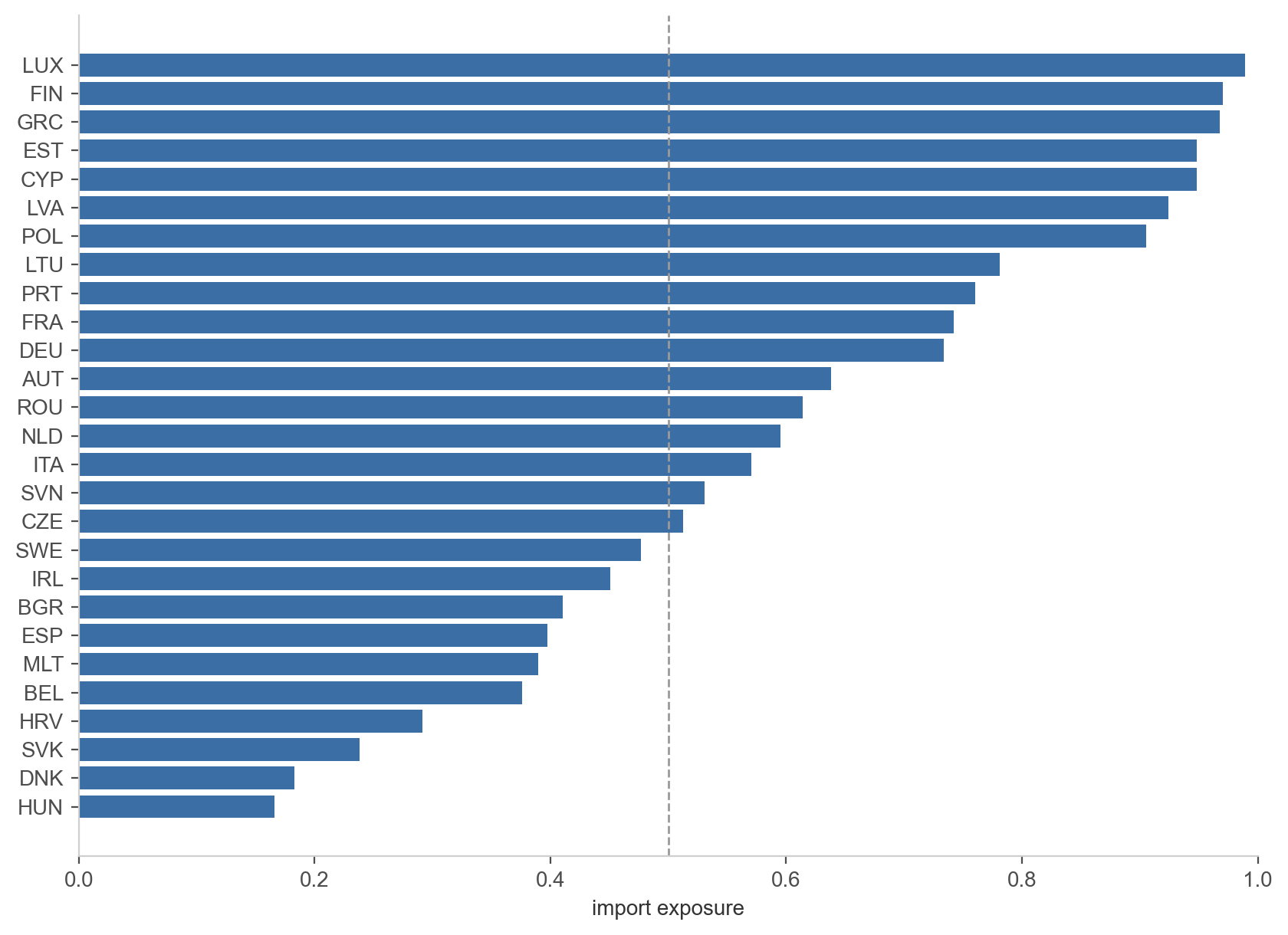}
  \caption{Import exposure of EU-27 countries by import value, the value counterpart of
  Figure~\ref{fig:exposure}. EU-27 mean 0.61.}
  \label{fig:exposure_val}
\end{figure}

\begin{figure}[H]
  \centering
  \includegraphics[width=0.62\textwidth]{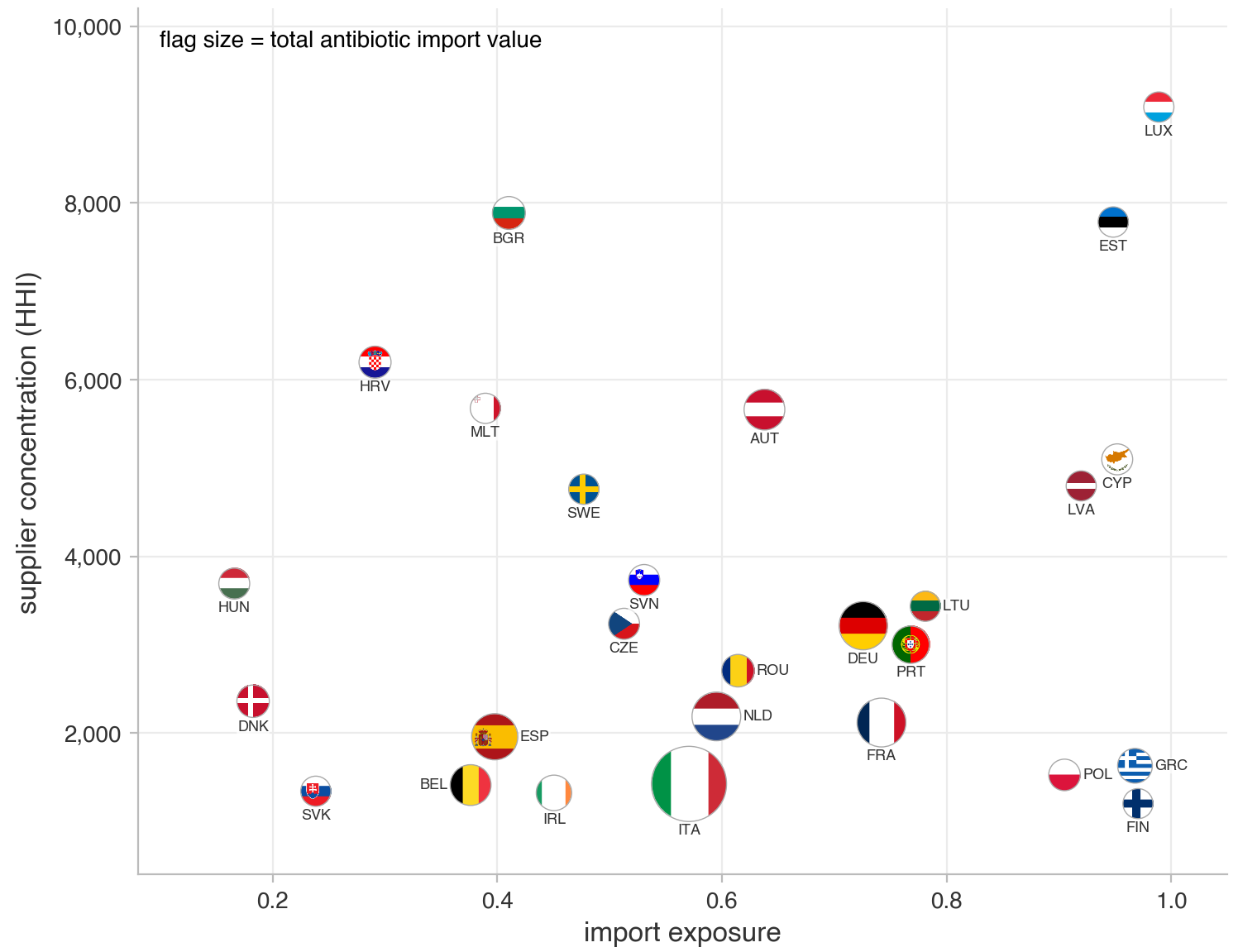}
  \caption{Fragility of EU-27 antibiotic sourcing by import value, the value counterpart of
  Figure~\ref{fig:fragility}.}
  \label{fig:fragility_val}
\end{figure}

\begin{figure}[H]
  \centering
  \includegraphics[width=0.7\textwidth]{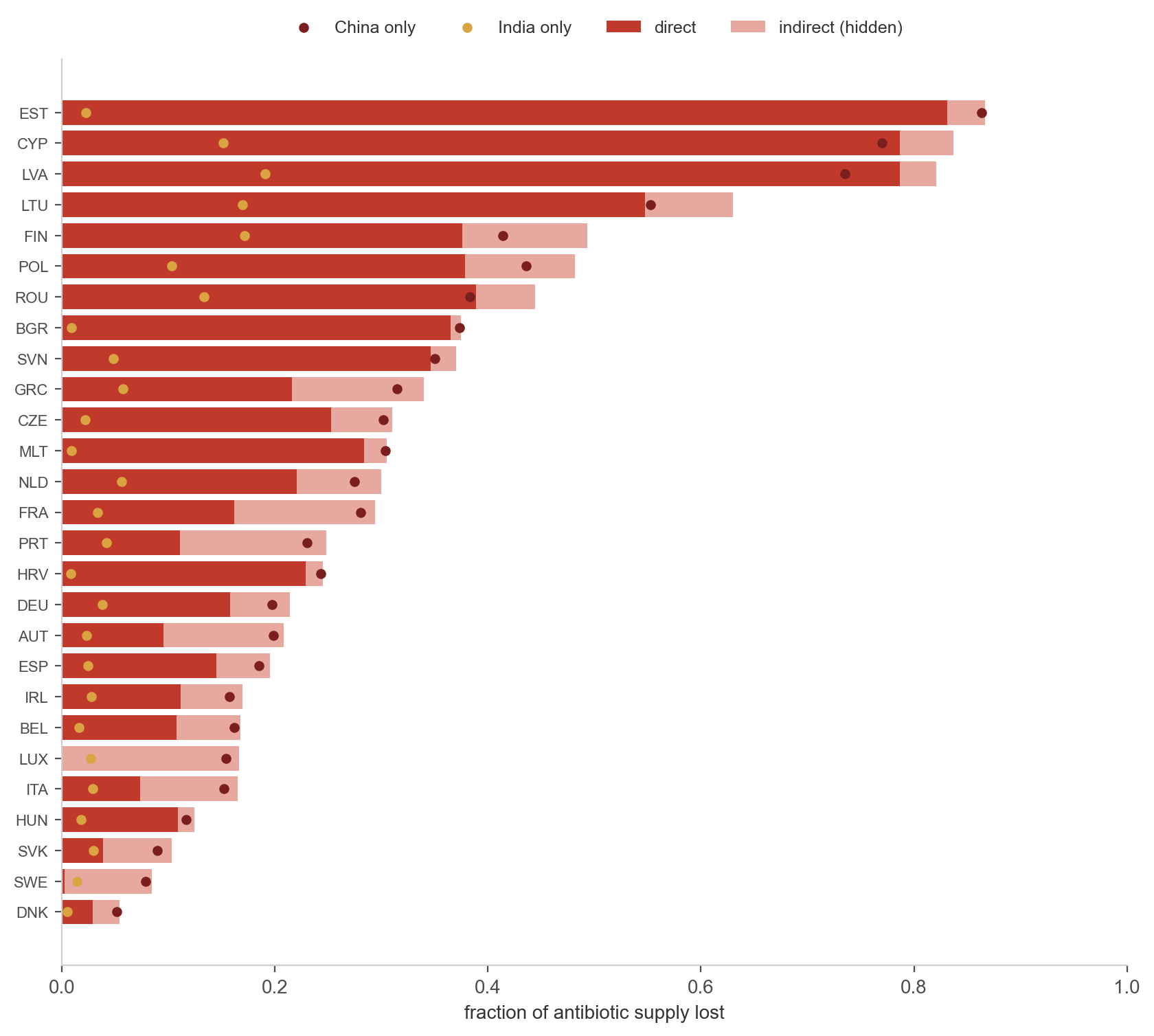}
  \caption{Exposure to a China and India export stop by import value, the value counterpart of
  Figure~\ref{fig:shock}. EU-27 mean loss 33\%, of which 21\% is indirect.}
  \label{fig:shock_val}
\end{figure}

\paragraph{Value counterparts of the risk figures.}
Figure~\ref{fig:exposure_fragility} and main-text Figure~\ref{fig:shock} use import volume; their value counterparts are shown here: import exposure
(Figure~\ref{fig:exposure_val}), fragility (Figure~\ref{fig:fragility_val}) and the export-stop shock
(Figure~\ref{fig:shock_val}).

\end{document}